\RequirePackage{fix-cm}
\documentclass{grounding-template}
\input{compile_compat.tex}
\usepackage{amsmath,amssymb}
\usepackage{afterpage}
\usepackage{float}
\usepackage{needspace}
\setcitestyle{numbers,square,sort&compress}
\hypersetup{
  pdftitle={Skydive-Neo: An Open-Source Native Full-Duplex Voice Computer-Use Agent},
  pdfauthor={Qize Yu, Zijian Wang, Yue Chen, Hongming Chen, Ji Xie, Ziteng Cui, Jiarui Lu, Yan Qin, Wenxuan Song, Haojun Zhang, Yuran Wang, Jiarui Wang, Minghua He, Liangwang Ruan, Jade Yang, Lingrui Mei, Xianming Liu, Haoang Li, Xiaofan Li, Yi Zou, Ping Luo, Shuchang Zhou},
}
\AtBeginDocument{%
  {\fontencoding{T1}\fontfamily{cmvtt}\selectfont}%
  \DeclareFontShape{T1}{cmvtt}{b}{n}{<->ssub*cmvtt/m/n}{}%
  \DeclareFontShape{T1}{cmvtt}{bx}{n}{<->ssub*cmvtt/m/n}{}%
  \DeclareFontShape{T1}{cmvtt}{b}{it}{<->ssub*cmvtt/m/it}{}%
  \DeclareFontShape{T1}{cmvtt}{bx}{it}{<->ssub*cmvtt/m/it}{}%
}
\makeatletter
\newcommand{\CompactContents}{%
  \small\setlength{\parskip}{0pt}%
  \renewcommand*\l@section[2]{\@dottedtocline{1}{0em}{1.6em}{\bfseries ##1}{##2}}%
  \renewcommand*\l@subsection[2]{\@dottedtocline{2}{1.6em}{2.5em}{##1}{##2}}%
  \renewcommand*\l@subsubsection[2]{\@dottedtocline{3}{4.1em}{3.3em}{##1}{##2}}%
}
\makeatother
\title{Skydive-Neo: An Open-Source Native Full-Duplex Voice Computer-Use Agent}

\author[1,2,*]{Qize~Yu}
\author[1,*,\ddagger]{Zijian~Wang}
\author[2,*]{Yue~Chen}
\author[3,*]{Hongming~Chen}
\author[7]{Ji~Xie}
\author[1]{Ziteng~Cui}
\author[1,4]{Jiarui~Lu}
\author[6]{Yan~Qin}
\author[6]{Wenxuan~Song}
\author[1]{Haojun~Zhang}
\author[5]{Yuran~Wang}
\author[8]{Jiarui~Wang}
\author[2]{Minghua~He}
\author[2]{Liangwang~Ruan}
\author[4]{Jade~Yang}
\author[4]{Lingrui~Mei}
\author[1]{Xianming~Liu}
\author[6]{Haoang~Li}
\author[7]{Xiaofan~Li}
\author[1,\dagger]{Yi~Zou}
\author[3,\dagger]{Ping~Luo}
\author[1,\dagger]{Shuchang~Zhou}

\affiliation[1]{XPeng Inc.}
\affiliation[2]{Peking University}
\affiliation[3]{The University of Hong Kong}
\affiliation[4]{Chinese Academy of Sciences}
\affiliation[5]{National University of Singapore}
\affiliation[6]{HKUST (GZ)}
\affiliation[7]{Zhejiang University}
\affiliation[8]{Nanjing University}
\contribution[*]{Equal contribution}
\contribution[\ddagger]{Project lead}
\contribution[\dagger]{Corresponding authors}
\titleteaser[\textbf{Skydive-Neo.} Slot-selective \texttt{CrossLink}, folding, and MTP (\emph{center}) power open-weights macOS/Windows voice control (\emph{left}) at $463$--$470$\,ms and $48.12\%$--$51.94\%$ on OSWorld-Verified (\emph{right}).]{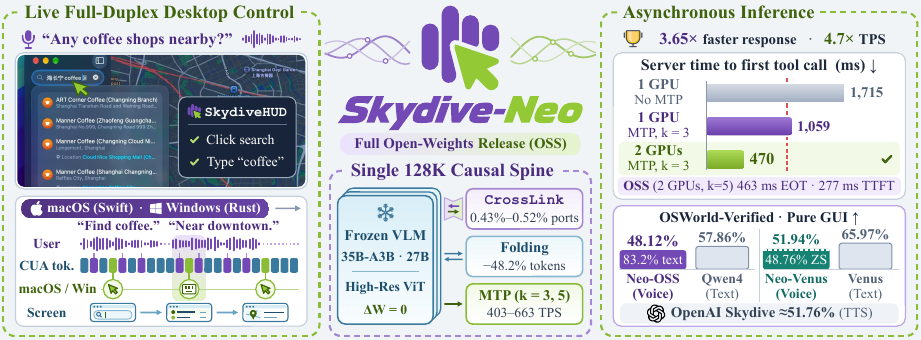}
\DeclareRobustCommand{\coverresourcelink}[1]{%
  \href{#1}{\textcolor{templatetitle}{\fontsize{8.8pt}{11pt}\selectfont\texttt{#1}}}}
\project{\coverresourcelink{https://skywalker-yqz.github.io/Skydive-Neo/}}
\code{\coverresourcelink{https://github.com/Skywalker-yqz/Skydive-Neo}}
\model{\coverresourcelink{https://huggingface.co/Skywalker0410/Skydive-Neo}}

\newtcolorbox{neoquestions}{
  enhanced, frame hidden, sharp corners, colback=blue!5,
  borderline west={2pt}{0pt}{blue!70!black},
  boxsep=0pt, left=8pt, right=8pt, top=6pt, bottom=4pt,
  before upper={\setlength{\parskip}{3pt}},
  before skip=7pt plus 2pt minus 1pt, after skip=10pt plus 2pt minus 2pt
}
\newtcolorbox{neonote}{
  enhanced jigsaw, colback=blue!5, colframe=blue!70!black,
  arc=5pt, boxrule=0.8pt, boxsep=5pt,
  left=2pt, right=2pt, top=2pt, bottom=2pt,
  drop shadow=gray!50!white,
  before skip=12pt plus 2pt minus 2pt, after skip=12pt plus 2pt minus 2pt
}

\abstract{Full-duplex interaction lets a computer-use agent (CUA) listen to the user, watch a live graphical user interface (GUI), and act without waiting for the user to finish a turn. OpenAI's Skydive shows such an agent with live mid-task voice steering, but it is closed-source, and open efforts only wrap off-the-shelf models. Training an open-source native full-duplex voice CUA is hard for three reasons: (i) end-to-end audio fine-tuning of a vision-language model (VLM) degrades its semantic comprehension and visual grounding, (ii) automatic speech recognition (ASR) cascades wait until the user finishes speaking, drop stress and pause cues, and turn transcription errors into wrong actions, and (iii) dual-backbone speech models keep audio on a millisecond clock while screenshots and tool outputs arrive in bursts, so the two streams fall out of step. We introduce \textbf{Skydive-Neo}, which keeps a pretrained VLM frozen and trains only a causal audio adapter and low-rank \texttt{CrossLink} ports that add speech features at dedicated audio tokens. The frozen VLM still passes exact gradients to these modules, and the same VLM run on the transcript serves as the text teacher, so training needs no cross-entropy loss on external labels. Speech, screenshots, and actions share one causal token sequence, and a native or distilled Multi-Token Prediction (MTP) head drafts several tokens per step while encoding screens and audio as the user speaks. On 361-task spoken OSWorld-Verified, our full open-weights release (\textbf{Skydive-Neo-OSS}) reaches $48.12\%$ ($83.2\%$ of its $57.86\%$ text score, rising to $51.94\%$ on Agent-Venus), and our 27B variant scores $47.50\%$ on the clean subset ($\approx 51.76\%$ for OpenAI's closed-source Skydive). Across Skydive-12, Skydive-Real-20 ($70.0\%$), and macOS/Windows, Skydive-Neo responds in $463$--$470$\,ms.}

\begin{document}
\maketitle
\thispagestyle{empty}
\clearpage
{\CompactContents\tableofcontents}
\clearpage

\afterpage{%
\begin{figure}[H]
  \centering
  \includegraphics[width=\textwidth]{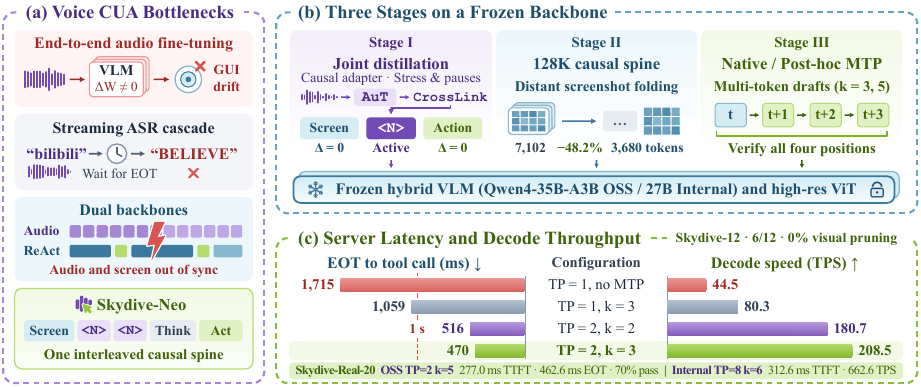}
  \caption{\textbf{Overview of Skydive-Neo.} \textbf{(a)} Contrasting end-to-end audio fine-tuning ($\Delta W \neq 0$, GUI drift), streaming ASR cascades (EOT wait and transcription errors), and dual-backbone speech models (audio-visual clock tearing) with our single interleaved causal spine. \textbf{(b)} Three-stage design on hybrid VLMs (35B-A3B OSS and 27B Internal) and high-resolution \texttt{ViT} spanning joint causal-adapter and \texttt{CrossLink} distillation preserving vocal stress and pauses (Stage~I), 128K interleaving with distant screenshot folding (Stage~II), and multi-position MTP verification (Stage~III). \textbf{(c)} Server latency ($\downarrow$) and lossless decode speed ($\uparrow$) at $0\%$ visual pruning on Skydive-12 and Skydive-Real-20.}\label{fig:overview}
\end{figure}
}
\section{Introduction}
\label{sec:intro}

To collaborate on a live graphical user interface (GUI), a computer-use agent (CUA) must be full-duplex: it listens to spontaneous speech, watches the screen change, and carries out multi-step mouse and keyboard actions at the same time, while the user can still redirect it by voice mid-task (Figure~\ref{fig:teaser}). Most open desktop agents instead rely on turn-based text prompts, which compete with the task for the user's keyboard, cursor, and visual attention~\cite{xie2024osworld,wang2026opencua,wang2025ui}. OpenAI's Skydive combines native voice interaction, live mid-task voice steering, and near-instant action responses.
Its model weights, training recipe, and serving stack are undisclosed, and early community projects wrap external orchestration pipelines around off-the-shelf models without training the model itself~\cite{shen2023hugginggpt,agashe2025agent,yang2026duplexcascade}. The community therefore still lacks an open-source native full-duplex voice CUA trained at the model level.

Building such an agent on an open-source vision-language model (VLM) runs into three bottlenecks (Figure~\ref{fig:overview}a). First, end-to-end audio fine-tuning changes the VLM's weights and erodes its semantic comprehension, pixel-level GUI coordinate grounding, and structured tool calling~\cite{ding2025kimi,wu2025step,xu2025qwen3,yu2026groundingpi}. Second, cascaded automatic speech recognition (ASR) pipelines and discrete text harnesses keep the VLM weights intact, but they start visual planning only after the user finishes speaking, discard stress and pause cues, and pass transcription errors on to actions in quiet, hesitant, or code-switched speech~\cite{radford2023robust,khattab2023dspy,lin2026full,yang2026duplexcascade}. For example, streaming ASR turns a spoken ``do not execute deployment'' into ``execute deployment''. Third, dual-backbone full-duplex speech models keep audio on a continuous millisecond clock, while their visual reasoning-and-acting (ReAct)~\cite{yao2022react} loop receives high-resolution screenshots and variable-length tool outputs in bursts, so the two streams fall out of step, which we call \emph{clock tearing}~\cite{defossez2024moshi,wang2024freeze,shi2025voila,fang2026bayling}.
Sequential multimodal prefill and token-by-token decoding of GUI action schemas then add multi-second delays at every step~\cite{abhyankar2026osworld,wang2026opencua}. This raises a central question: \emph{how can an open-source VLM agent listen and act at the same time while keeping its semantic and visual grounding, staying steerable by voice mid-task, and responding within a second?}

Three observations show that neither changing the backbone nor wrapping it in text is necessary. First, a frozen VLM still passes exact gradients back to trainable modules placed before its layers, and modules that add input only at audio positions leave its computation on text and screen input without speech exactly unchanged. Second, injecting speech as continuous hidden states keeps the stress and hesitation pauses that discrete ASR transcripts strip, and the frozen VLM run on the transcript can serve as its own text teacher, so training needs no cross-entropy (CE) loss on external action labels that would shift the agent's policy. Third, audio encoding, high-resolution screen perception, tool execution, and speculative drafting can run as modular specialists (\emph{organs}) that share one interleaved causal token sequence (the causal \emph{spine}) through slot-selective \texttt{CrossLink} bridges~\cite{liang2024mixture,yu2026skydiveduobridgedont} (Figure~\ref{fig:teaser} and Figure~\ref{fig:overview}a).

Guided by these observations, we introduce \textbf{Skydive-Neo}, a full-stack open-source native full-duplex voice CUA built in three stages on a frozen VLM (Figure~\ref{fig:overview}b). Stage~I gives the VLM native speech comprehension without changing its weights. We keep the streaming audio encoders, the hybrid VLM~\cite{yang2025gated}, and its high-resolution vision encoder frozen, and jointly distill only a causal audio adapter and slot-selective \texttt{CrossLink} ports, low-rank layers that add speech features at audio tokens. The audio pass is aligned to the text-teacher pass of the same VLM through forward Kullback-Leibler (KL) divergence, hidden-state anchors before each decision, and turn-taking gate self-distillation, with no external CE loss. Stage~II addresses clock tearing over long desktop sessions. We interleave audio slots, screenshots, controllable micro-reasoning, spoken or text replies, and GUI tool calls along the single causal spine using 3D positional indexing~\cite{bai2025qwen3}, schedule duplex speech and actions by safety tier, and fold distant screenshots to bound context growth. Stage~III speeds up responses without modifying the VLM or the trained audio bridges, pairing native or post-hoc self-distilled Multi-Token Prediction (MTP)~\cite{gloeckle2024better,liu2024deepseek,kirchenbauer2026multi} with fused multi-step recurrent verification kernels~\cite{leviathan2023fast,li2026eagle} and speech-overlapped visual pre-encoding. One unified codebase and desktop protocol support both a full open-weights release (\textbf{Skydive-Neo-OSS}, bridging public Qwen3-Omni~\cite{xu2025qwen3} hearing onto frozen Qwen4-35B-A3B) and our 27B hybrid design (\textbf{Skydive-Neo-Internal}) across native macOS and Windows clients.

Because existing GUI benchmarks~\cite{xie2024osworld,li2025screenspot,yuan2026osworld2} evaluate turn-locked text prompts rather than live voice steering, we convert OSWorld-Verified~\cite{xie2024osworld} to speech with text-to-speech (TTS) synthesis and construct two live full-duplex benchmarks, Skydive-12 and the 20-scenario streaming suite Skydive-Real-20. Across all 361 pure-GUI tasks of spoken OSWorld-Verified, Skydive-Neo-OSS reaches $48.12\%$ ($83.2\%$ of its $57.86\%$ written-text score), and transplanting its audio bridge onto frozen Agent-Venus~\cite{venus2026agentvenus} reaches $48.76\%$ zero-shot and $51.94\%$ after zero-CE re-alignment ($65.97\%$ text). On our 27B variant, zero-CE self-distillation cuts cross-modal validation KL by $58.3\%$ ($67.1\%$ on GUI trajectories), reaching $47.50\%$ Pass@1 ($57.50\%$ Pass@2) on the 40-task clean subset ($60.00\%$ for text and $\approx 51.76\%$ for OpenAI's closed-source Skydive as a reference) while keeping $91.67\%$ spoken GUI accuracy ($0.0$\,px median drift) on quiet and code-switched speech where ASR cascades fail. Coupling MTP with speech-overlapped pre-encoding reaches $70.0\%$ on Skydive-Real-20 at $402.6$ tokens per second (TPS), $277$\,ms voice time to first token (TTFT), and $463$\,ms server end-of-turn latency with tensor parallelism (TP) of 2 on Skydive-Neo-OSS ($82.14\%$ 5-draft acceptance), while lifting Skydive-Neo-Internal from $44.5$ to $208.5$\,TPS at $470$\,ms ($\mathrm{TP}=2$, $888$\,ms physical Mac control) and $662.6$\,TPS at $313$\,ms TTFT ($\mathrm{TP}=8$, Figure~\ref{fig:overview}c). Distant screenshot folding cuts active context by $48.2\%$, and native macOS (Swift) and Windows (Rust) clients (\texttt{SkydiveHUD}) handle hesitation pauses, self-repair, background chatter, and sub-second voice pivots.

\Needspace{6\baselineskip}
In summary, our main contributions are fourfold:
\begin{itemize}
    \item \textbf{Voice bridging on frozen VLMs.} We propose Skydive-Neo across full open-weights (\texttt{Skydive-Neo-OSS}, 35B-A3B) and 27B (\texttt{Skydive-Neo-Internal}) releases with native macOS and Windows clients, aligning causal audio adapters and slot-selective \texttt{CrossLink} ports via zero-CE text-teacher self-distillation that preserves paralinguistic cues and transfers across frozen backbones.
    \item \textbf{Single-spine full-duplex runtime with native and post-hoc MTP.} We interleave audio slots, high-resolution screenshots, and tool actions along one causal spine with safety-tiered duplex scheduling and distant screenshot folding, so audio and screen reasoning share one clock. Pairing native or post-hoc MTP speculation with fused multi-step verification, zero-copy state arenas, and speech-overlapped pre-encoding sustains high draft acceptance and sub-second latency.
    \item \textbf{Orthogonal composition on a frozen VLM.} We validate that \texttt{CrossLink} audio bridging, controllable micro-reasoning, and MTP acceleration compose orthogonally on the same frozen VLM.
    \item \textbf{Live full-duplex benchmarks.} We construct Skydive-12 and Skydive-Real-20 to evaluate live full-duplex voice steering of desktop agents.
\end{itemize}

\section{Related Work}
\label{sec:related_work}

\subsection{Full-Duplex Speech and Voice Foundation Models}
\label{sec:rw_duplex}

Recent omni-modal and audio foundation models unify speech with text by adapting shared transformer backbones on discretized or hybrid acoustic representations, including GPT-4o~\cite{hurst2024gpt}, Step-Audio~\cite{huang2025step}, Qwen2.5-Omni~\cite{xu2025qwen25omni}, Kimi-Audio~\cite{ding2025kimi}, Step-Audio~2~\cite{wu2025step}, and Qwen3-Omni~\cite{xu2025qwen3}, yet mutating post-trained weights risks perturbing reasoning priors~\cite{guo2025deepseek,yu2026longr} and fine-grained visual grounding. Full-duplex dialogue systems move beyond turn-taking via parallel inner-monologue streams in Moshi~\cite{defossez2024moshi}, chunked adapters over a frozen large language model (LLM) in Freeze-Omni~\cite{wang2024freeze}, and recent streaming, autoregressive, or discrete-diffusion duplex architectures such as LSLM~\cite{ma2025language}, Voila~\cite{shi2025voila}, BayLing-Duplex~\cite{fang2026bayling}, and Diffuplex~\cite{chen2026fullduplexspokenlanguagemodeling}. Building on modular parameter untying~\cite{liang2024mixture,deng2025emerging,shi2026lmfusion}, our sister work Skydive Duo~\cite{yu2026skydiveduobridgedont} bridges a causal speech tower onto a frozen LLM through low-rank \texttt{CrossLink} projections across symmetric dual causal histories for real-time spoken dialogue. However, existing full-duplex models target speech-only conversation or dual-backbone streaming that suffers audio-visual clock tearing under bursty screen observations, whereas Skydive-Neo extends non-destructive latent bridging to a single-spine native full-duplex voice CUA with intact semantic and visual competence.

\subsection{Computer-Use and GUI Agents}
\label{sec:rw_cua}

Realistic desktop and high-resolution GUI benchmarks spanning OSWorld~\cite{xie2024osworld}, ScreenSpot-Pro~\cite{li2025screenspot}, OSWorld-Human~\cite{abhyankar2026osworld}, and OSWorld~2.0~\cite{yuan2026osworld2} have propelled agents that perceive live interfaces and execute multi-step mouse and keyboard actions. Compositional agentic systems such as Agent~S2~\cite{agashe2025agent} and multi-rollout scaling frameworks~\cite{gonzalez2025scaling} pair frontier VLMs with specialist grounding, interaction memory~\cite{huang2026memsteer}, and hierarchical planning. In parallel, native open-source GUI foundation models including UI-TARS~\cite{qin2025ui}, Qwen2.5-VL~\cite{bai2025qwen2}, GUI-R1~\cite{luo2025gui}, OpenCUA~\cite{wang2026opencua}, UI-TARS-2~\cite{wang2025ui}, and Qwen3-VL~\cite{bai2025qwen3} internalize pixel-level grounding and ReAct~\cite{yao2022react} policies directly from screenshots, complemented by recent advances in guided high-resolution, primitive-based, and code-structured visual perception~\cite{li2025screenspot,yu2026groundingpi,wei2026zoomlynx,yu2026codingdino}. Meanwhile, building on foundational speculative decoding~\cite{leviathan2023fast} and MTP~\cite{gloeckle2024better,liu2024deepseek}, recent acceleration methods such as EAGLE-3~\cite{li2026eagle}, self-distilled MTP~\cite{kirchenbauer2026multi}, and parallel grounded decoding~\cite{yu2026groundanything} substantially speed up autoregressive generation. Existing open GUI agents nevertheless remain locked to turn-based text prompts that compete for the user's keyboard and cursor while incurring multi-second step latency~\cite{abhyankar2026osworld}, whereas Skydive-Neo brings live mid-task voice steering and sub-second responsiveness directly to an open-source VLM desktop agent.

\subsection{Full-Duplex Voice and Multimodal Interactive Agents}
\label{sec:rw_interactive}

Connecting spoken or multimodal inputs with tool execution has traditionally relied on external orchestration harnesses, ranging from classic tool routers and declarative text-gradient pipelines~\cite{shen2023hugginggpt,khattab2023dspy,yuksekgonul2024textgrad} to cascaded speech wrappers piping Whisper~\cite{radford2023robust} transcripts or micro-turn cascades such as DuplexCascade~\cite{yang2026duplexcascade} into frozen agents. Recent interactive models including VITA-1.5~\cite{fu2026vita} and DuplexSLA~\cite{zhang2026duplexsla} advance real-time vision-speech chat or synchronized speech-action calling, yet as Full-Duplex-Bench-v3~\cite{lin2026full} reveals under real-world disfluency, external ASR cascades stall until utterance completion and propagate transcription errors while spoken dialogue models lack high-resolution GUI control. OpenAI's Skydive recently demonstrated a landmark leap in desktop agency by uniting native voice interaction, live mid-task voice steering, and near-instantaneous GUI execution, yet it remains closed-source while open community efforts still wrap external speech pipelines around turn-based agents. Connecting differentiable latent bridging~\cite{yu2026skydiveduobridgedont} with frontier multimodal, embodied world-action, and self-evolving agent paradigms~\cite{comanici2025gemini,intelligence2025pi_,yu2026affordancevla,wang2026openwam,song2026uniwam,zhang2026darwin,huang2026levels}, Skydive-Neo bridges this gap as an open-source, model-level reproduction and architectural hypothesis for Skydive, offering design insights for full-duplex interaction across digital CUAs, physical RUAs, and growable multi-organ intelligence.

\section{Method}
\label{sec:method}

\begin{figure}[t]
  \centering
  \includegraphics[width=\textwidth]{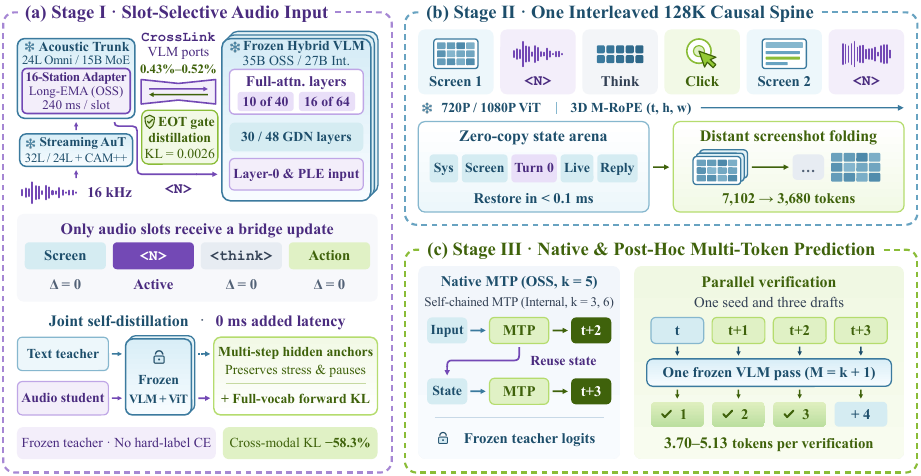}
  \caption{\textbf{Skydive-Neo Architecture.} \textbf{(a)} Stage~I routes 16\,kHz speech through streaming \texttt{AuT}, an acoustic-semantic trunk (24-layer Qwen3-Omni Thinker in OSS or 15B MoE in Internal), and \texttt{CAM++} into a 16-station causal audio adapter (with long-EMA recurrence in OSS and EOT gate regularization) and slot-selective \texttt{CrossLink} ports ($\Delta = 0$ outside \texttt{<N>}), aligned via multi-step hidden anchors and full-vocab forward KL with zero CE. \textbf{(b)} Stage~II interleaves 720P/1080P \texttt{ViT} screenshots, \texttt{<N>} slots, reasoning, and actions along one 128K causal spine under 3D M-RoPE with a zero-copy state arena ($<0.1$\,ms restore) and distant screenshot folding ($7{,}102 \to 3{,}680$ tokens). \textbf{(c)} Stage~III verifies $k$ drafts from a native ($k = 5$ in OSS) or self-chained ($k \in \{3, 6\}$ in Internal) MTP head per VLM pass.}
  \label{fig:arch}
\end{figure}

\textbf{Skydive-Neo} is an open-source native full-duplex voice computer-use agent (CUA) that equips a pretrained vision-language model (VLM) with continuous speech comprehension, mid-task voice steerability, and sub-second GUI execution without modifying backbone weights. One unified runtime and desktop protocol support two frozen-backbone instantiations: \textbf{Skydive-Neo-OSS}, a complete open-weights release built on Qwen4-35B-A3B, and \textbf{Skydive-Neo-Internal}, our 27B hybrid VLM architecture with partial public weights. We first formalize full-duplex desktop interaction and slot-selective non-audio invariance (Section~\ref{sec:method_overview}). We then present our three-stage architecture spanning slot-selective \texttt{CrossLink} audio bridging, single-spine 128K interleaving, and Multi-Token Prediction (MTP) speculation (Section~\ref{sec:method_arch}, Figure~\ref{fig:arch}), followed by zero-CE text-teacher self-distillation and cross-platform streaming inference (Section~\ref{sec:method_train_infer}).

\subsection{Overview and Problem Formulation}
\label{sec:method_overview}

\paragraph{Full-Duplex Voice-GUI Stream.}
Unlike turn-locked text agents that block on static prompts, a native full-duplex voice CUA processes two concurrent streams: a continuous 16\,kHz user audio waveform partitioned causally into $\Delta\tau = 240$\,ms speech slots, and an evolving high-resolution (720P or 1080P) screen stream $\{I_m\}$. At each cycle, conditioning on newly arrived audio slots, screenshots, and interaction history, the policy emits an optional controllable micro-reasoning span (\texttt{<think>}) followed by a structured call over two complementary tools: (i) \texttt{computer\_use} for pixel-grounded mouse and keyboard actions (click, drag, type, hotkey, scroll, or terminate), and (ii) \texttt{reply} for spoken-language conversation or screen question answering, carrying a boolean flag (\texttt{continue\_previous\_task}) that resumes unfinished GUI workflows immediately after answering side remarks. Under latest-instruction priority, mid-task spoken overrides supersede pending plans without resetting session context.

\paragraph{Exact Input Gradients and Non-Audio Invariance.}
Post-trained VLM reasoning and grounded tool policies depend on delicate layer-wise activation trajectories~\cite{ping2026longact} that direct audio fine-tuning easily perturbs. Keeping VLM weights $\Theta_{\text{VLM}}$ frozen, we index all positions $t \in \{1, \dots, T\}$ along one causal timeline with a binary audio-slot mask $\mu_t = \mathbb{I}[t \in \mathcal{S}_{\text{aud}}] \in \{0, 1\}$, where $\mu_t = 1$ strictly at dedicated audio placeholder slots (\texttt{<N>}) and $\mu_t = 0$ on all system, visual, \texttt{<think>}, and action tokens. For any frozen linear projection $W \in \Theta_{\text{VLM}}$ with slot-gated residual $\mu_t \Delta_t(\theta_{\text{link}})$ under alignment loss $\mathcal{L}$, forward and backward propagation satisfy:
\begin{equation}
\begin{gathered}
y_t = W n_t + \mu_t \Delta_t(\theta_{\text{link}}), \qquad
\nabla_{n_t}\mathcal{L} = W^{\top}\nabla_{y_t}\mathcal{L}, \qquad
\left. y_t \right|_{\mu_t = 0} \equiv W n_t.
\end{gathered}
\label{eq:invariance}
\end{equation}
Frozen matrices $W$ thus propagate exact Jacobian-transpose gradients $\nabla_{n_t}\mathcal{L}$ across all layers into upstream bridge parameters $\theta_{\text{link}}$ ($\Delta W = 0$), while every non-audio position ($\mu_t = 0$) executes the bit-exact native visual-action circuit ($\Delta = 0$, Figure~\ref{fig:arch}a), letting the unperturbed VLM serve as its own pure-text teacher.

\subsection{Architecture}
\label{sec:method_arch}

\paragraph{Stage I: Slot-Selective Audio Bridging via Causal Adapter, Layer-0, and Sparse \hspace{0.08em}\texttt{CrossLink}.}
Incoming 16\,kHz speech traverses a frozen causal streaming audio encoder (\texttt{AuT}) producing frames every $\Delta\tau = 240$\,ms (Figure~\ref{fig:arch}a), paired with a frozen acoustic-semantic trunk and causal 240\,ms speaker-prosody features (\texttt{CAM++}~\cite{wang2023cam++}). A 16-station causal audio adapter aggregates multi-depth acoustic-prosodic representations $\{s_t^{(l)}\}$ at each audio slot $t \in \mathcal{S}_{\text{aud}}$ and is jointly distilled with downstream \texttt{CrossLink} ports~\cite{yu2026skydiveduobridgedont}, adding zero runtime layers outside audio slots. Rather than computing quadratic cross-tower attention across our hybrid VLM trunk (alternating Gated DeltaNet (\texttt{GDN})~\cite{yang2025gated} linear-attention layers with full causal self-attention layers $\mathcal{I}_{\text{FA}}$), we inject speech states strictly at \texttt{<N>} slots via Layer-0 ports and 16 sparse \texttt{CrossLink} stations $\mathcal{I}_{\text{link}}$:
\begin{equation}
\begin{gathered}
h_t^{(0)} = e_t + \mu_t B_0\bigl(A_0 s_t^{(0)}\bigr), \\
p_t^{(l)} = W_p^{(l)} n_t^{(l)} + \mu_t B_p^{(l)}\bigl(A_{\text{attn}}^{(l)} s_t^{(l)}\bigr), \quad p \in \{q, k, v\}, \quad l \in \mathcal{I}_{\text{link}} \cap \mathcal{I}_{\text{FA}},
\end{gathered}
\label{eq:crosslink}
\end{equation}
where $e_t$ is the token embedding (learned slot embeddings on $\mathcal{S}_{\text{aud}}$ and \texttt{ViT} features on image tokens), $n_t^{(l)}$ is the pre-normalized VLM state, and $(A_{(\cdot)}, B_{(\cdot)})$ are low-rank projections with zero-initialized target matrices $B_{(\cdot)} = 0$~\cite{hu2021lora,zhang2023adding} for exact identity initialization. Analogous rank-$r$ slot-masked residuals couple attention output and FFN/MoE projections across all $l \in \mathcal{I}_{\text{link}}$.

We instantiate Stage~I in two coexisting architectures (full tensor mappings appear in Appendix~\ref{app:impl}): (i) \textbf{Skydive-Neo-Internal} pairs a 24-layer causal \texttt{AuT} and a proprietary 15B Mixture-of-Experts (MoE) acoustic trunk with a 16-station causal audio adapter ($0.98$B) bridged onto a frozen 64-layer, 27B dense hybrid VLM ($d = 5{,}120$, 48 \texttt{GDN} and 16 full-attention layers) via Layer-0 and 16 full-attention stations ($\mathcal{I}_{\text{link}} = \mathcal{I}_{\text{FA}} = \{3, 7, \dots, 63\}$, $r = 192$, $0.43\%$ VLM ports). (ii) \textbf{Skydive-Neo-OSS} replaces the proprietary acoustic trunk with fully public encoders, combining 16 odd-layer taps from a 32-layer streaming \texttt{AuT} ($0.65$B) and 16 multi-depth taps from the frozen 24-layer Qwen3-Omni Thinker prefix~\cite{xu2025qwen3} with \texttt{CAM++}. Its 16 causal adapter stations ($d_{\text{ada}} = 512$, $352.6$M) incorporate an inter-station vertical residual highway, 3-slot ($720$\,ms) causal depthwise convolution, and parallel-scan per-utterance long exponential moving averages (long-EMA) alongside lightweight acoustic-brain duplex turn and barge-in heads, bridging onto the frozen 40-layer Qwen4-35B-A3B sparse MoE hybrid VLM ($d = 2{,}048$, 30 \texttt{GDN} and 10 full-attention layers, 3B active parameters) through Layer-0 and per-layer embedding (\texttt{PLE}, $r_{\text{ple}} = 256$) ports plus 16 \texttt{CrossLink} stations ($r = 384$, $0.52\%$ VLM ports across all 10 full-attention layers and 6 \texttt{GDN} layers).

\paragraph{Stage II: Single-Spine 128K Interleaving and Distant Screenshot Folding.}
To eliminate the audio-visual clock tearing of dual-backbone speech-ReAct~\cite{yao2022react} systems, we serialize high-resolution \texttt{ViT} screenshots, 240\,ms \texttt{<N>} audio slots, reasoning traces, and tool calls along a single 128K causal spine under variable-length packed attention~\cite{dao2024flashattention} (Figure~\ref{fig:arch}b). Unified 3D Multimodal RoPE (\texttt{3D M-RoPE})~\cite{bai2025qwen3} assigns 1D-equivalent coordinates $(p, p, p)$ to text and \texttt{<N>} slots ($p \leftarrow p + 1$), while assigning $(p,\, p + h,\, p + w)$ across $(H_g/2)(W_g/2)$ spatially merged tokens for each $(1, H_g, W_g)$ screenshot grid ($p \leftarrow p + \max(H_g, W_g)/2$). To bound visual history growth over multi-step workflows without breaking trajectory continuity~\cite{song2026rethinking}, distant screenshot folding triggers whenever active screens exceed $K_{\max}$: it excises dense visual tokens from the $K_{\text{fold}}$ oldest intermediate screens while retaining the initial anchor, the $K_{\max} - K_{\text{fold}}$ latest high-resolution screens, and all interleaved spoken \texttt{<N>} turns and symbolic action records.

\paragraph{Stage III: Native and Post-Hoc Multi-Token Prediction Organ.}
Because GUI tool calls follow structured schemas, we accelerate decoding without altering $\Theta_{\text{VLM}}$ or \texttt{CrossLink} via one shared MTP layer $\mathcal{F}_{\text{MTP}}$ atop the final normalized VLM state $\tilde{h}_t \in \mathbb{R}^{d}$ (Figure~\ref{fig:arch}c). Given $\tilde{h}_t$ and shifted embedding $e(x_{t+1})$, $\mathcal{F}_{\text{MTP}}$ projects $W_{\text{fc}}\bigl[\mathrm{RMSNorm}(e(x_{t+1})) \,\|\, \mathrm{RMSNorm}(\tilde{h}_t)\bigr] \in \mathbb{R}^{d}$ through one gated causal attention and FFN/MoE block under shared 3D M-RoPE, using the frozen head $W_{\text{head}}$ to draft $k \in \{3, 5, 6\}$ speculative tokens. Because zero-CE latent bridging keeps spoken hidden states on the VLM's native text manifold, \texttt{Skydive-Neo-OSS} directly reuses Qwen4-35B-A3B's frozen native MTP head ($k = 5$), whereas \texttt{Skydive-Neo-Internal} supports both native MTP and a post-hoc self-chained MTP organ ($k \in \{3, 6\}$).

\subsection{Training and Inference}
\label{sec:method_train_infer}

\paragraph{Paralinguistic-Preserving Zero-CE Text-Teacher Self-Distillation.}
Even with $\Theta_{\text{VLM}}$ frozen, supervising audio bridges with hard cross-entropy ($\mathcal{L}_{\text{CE}}$) on external action labels causes behavioral policy drift, as slight label-policy mismatches force audio ports to act as an implicit soft prompt perturbing native tool habits. Discrete ASR transcripts suffer the opposite flaw: collapsing speech into text discards vocal stress, hesitation pauses, and self-repair cues while forcing downstream hallucination whenever recognition errs. Setting $\lambda_{\text{CE}} = 0$, we align our causal audio adapter and \texttt{CrossLink} ports via self-distillation on the same frozen VLM (Figure~\ref{fig:arch}a, bottom), letting continuous hidden states retain paralinguistic stress and pause structure that complements text-teacher semantics. Sharing identical \texttt{ViT} embeddings per episode, a gradient-free pure-text teacher pass ($\mu_t \equiv 0$ on reference transcripts) yields states $\tilde{h}_t^T$ and full-vocabulary distributions $P_T(\cdot \mid t)$, while a paired audio student pass ($\mu_t = 1$ on spoken \texttt{<N>} slots) yields $\tilde{h}_t^S$ and $P_S(\cdot \mid t)$. With state distance $d(u, v) = \bigl(1 - \cos(u, v)\bigr) + \beta\,\mathrm{SmoothL1}(u, v)$, we align forward KL and hidden states across assistant tokens $\mathcal{S}_{\text{asst}}$ and pre-decision anchors $\mathcal{S}_{\text{anc}}$ (placed at post-audio turn boundaries and before subsequent multi-image ReAct steps to curb long-horizon drift), regularized by turn-taking gate self-distillation $\mathcal{L}_{\text{gate}}$ against the frozen reference endpointing and diarization heads:
\begin{equation}
\begin{gathered}
\mathcal{L}_{\text{bridge}} = \frac{1}{|\mathcal{S}_{\text{asst}}|} \sum_{t \in \mathcal{S}_{\text{asst}}} \Bigl( \mathrm{KL}\bigl(P_T(\cdot \mid t) \,\|\, P_S(\cdot \mid t)\bigr) + \lambda_{\text{hid}}\, d\bigl(\tilde{h}_t^S, \tilde{h}_t^T\bigr) \Bigr) \\
+ \frac{\lambda_{\text{anc}}}{|\mathcal{S}_{\text{anc}}|} \sum_{u \in \mathcal{S}_{\text{anc}}} d\bigl(\tilde{h}_u^S, \tilde{h}_u^T\bigr) + \lambda_{\text{gate}}\,\mathcal{L}_{\text{gate}} + \lambda_{\text{reg}} \|\theta_{\text{link}} - \theta_0\|_2^2,
\end{gathered}
\label{eq:self_distill}
\end{equation}
using $\lambda_{\text{hid}} = 0.5$, $\lambda_{\text{anc}} = 1.0$, $\lambda_{\text{gate}} = 0.3$, and 16-segment activation checkpointing over 128K trajectories.

\paragraph{Self-Chained Post-Hoc MTP Distillation.}
Freezing the VLM, \texttt{ViT}, and aligned \texttt{CrossLink} ports, Stage~III trains only $\mathcal{F}_{\text{MTP}}$ via two-step self-chaining~\cite{gloeckle2024better,liu2024deepseek,kirchenbauer2026multi} (Figure~\ref{fig:arch}c, left). Step $m = 1$ maps $(e(x_{t+1}), \tilde{h}_t) \mapsto \tilde{h}_{t,1}^{\text{MTP}}$ to predict $x_{t+2}$. To curb rollout drift across $k = 3$ runtime drafts, step $m = 2$ reuses $\mathcal{F}_{\text{MTP}}$ on $e(x_{t+2})$ and $\hat{h}_{t+1}$ (sampling $\tilde{h}_{t,1}^{\text{MTP}}$ with probability $p_{\text{chain}} = 0.65$ and $\tilde{h}_{t+1}$ otherwise) to predict $x_{t+3}$:
\begin{equation}
\begin{gathered}
\mathcal{L}_{\text{MTP}} = \sum_{m \in \{1, 2\}} \gamma_m \Bigl( (1 - \alpha)\, \mathcal{L}_{\text{CE}}\bigl(P_{\text{MTP}}^{(m)}(\cdot \mid t),\, x_{t+1+m}\bigr) + \alpha\, \mathrm{KL}\bigl(P_{\text{VLM}}(\cdot \mid t+m) \,\|\, P_{\text{MTP}}^{(m)}(\cdot \mid t)\bigr) \Bigr),
\end{gathered}
\label{eq:mtp_distill}
\end{equation}
with $\gamma_1 = 1.0$, $\gamma_2 = 0.45$, and $\alpha = 0.5$.

\paragraph{Asynchronous Inference, Zero-Copy Arena, and Cross-Platform Clients.}
At inference time, the text-teacher branch is omitted. Native macOS (Swift~6 and C++20) and Windows (Rust and Slint) desktop clients share one loopback or SSH-tunneled duplex HTTP protocol, capturing frame-gated screenshots and streaming 16\,kHz PCM chunks to overlap \texttt{ViT} screen pre-encoding and incremental \texttt{AuT} slot extraction with ongoing speech while running tail speaker-prosody extraction concurrently at neural end-of-turn (EOT). A zero-copy multi-slot state arena (\texttt{Sys}, \texttt{Screen}, \texttt{Turn~0}, \texttt{Live}, and \texttt{Reply}, plus folded-anchor cache slots, Figure~\ref{fig:arch}b) caches full-attention KV buffers and \texttt{GDN} recurrent states, switching contexts via pointer updates in under $0.1$\,ms upon voice interrupts or screenshot folding. At EOT, $\mathcal{F}_{\text{MTP}}$ drafts $k \in \{3, 5, 6\}$ tokens and the tensor-parallel VLM ($\mathrm{TP} \in \{2, 8\}$) verifies all $M = k + 1$ positions in one graph-captured pass~\cite{leviathan2023fast,li2026eagle} combining register-fused multi-step \texttt{GDN} recurrence, shared-KV grouped-query attention, and vectorized peer-to-peer all-reduce (Figure~\ref{fig:arch}c), committing $a + 1$ lossless tokens ($a \in \{0, \dots, k\}$) before a safety-tiered gate validates irreversible OS actions (further details appear in Appendix~\ref{app:impl}).

\Needspace{14\baselineskip}
\section{Experiments}
\label{sec:experiments}
\ifdefined\BenchmarkTableFont\else
\newcommand{\BenchmarkTableFont}{\normalfont}
\newcommand{\BenchHead}[1]{\begin{tabular}{@{}c@{}}#1\end{tabular}}
\colorlet{benchmarktype}{black!8}
\definecolor{benchmarkpurple}{HTML}{F5F1FA}
\definecolor{benchmarkgreen}{HTML}{F0F3E8}
\fi

We validate \textbf{Skydive-Neo} through experiments that answer four questions.

\begin{neoquestions}
\textbf{Q1:} How can a VLM agent realize a native voice architecture for computer use without degrading semantic comprehension, visual grounding, or policy priors, or relying on text cascades?

\textbf{Q2:} How can we scale this native bridged model into a tear-free native full-duplex voice CUA through single-spine interleaving and long-horizon trajectory adaptation?

\textbf{Q3:} How can an open-source native full-duplex voice CUA achieve Skydive-class instant action speed via MTP distillation and speech-overlapped pre-encoding without sacrificing accuracy?

\textbf{Q4:} Can \texttt{CrossLink} audio bridges and MTP acceleration organs compose orthogonally on a frozen anchor to establish Skydive-Neo as a general blueprint for growable, asynchronous multi-organ agents?
\end{neoquestions}

\subsection{Native Voice Architecture and Visual-Action Preservation}
\label{sec:exp_stage1}

\paragraph{Setup.}
To answer \textbf{Q1}, we evaluate both \textbf{Skydive-Neo-OSS} (frozen Qwen4-35B-A3B) and \textbf{Skydive-Neo-Internal} (frozen 27B hybrid VLM), and further test cross-backbone organ transfer onto the GUI-specialized 35B-A3B MoE model Agent-Venus~\cite{venus2026agentvenus} under two settings: \textbf{Skydive-Neo-Venus-ZS} (plugging the trained \texttt{Skydive-Neo-OSS} audio bridge directly onto frozen Agent-Venus zero-shot without retraining) and \textbf{Skydive-Neo-Venus} (re-aligning the 16-station long-EMA bridge via zero-CE text-teacher self-distillation on frozen Agent-Venus). Because OSWorld-Verified~\cite{xie2024osworld} has no official spoken track, we convert its written instructions into 16\,kHz speech via TTS ($100\%$ zero text leakage verified across $15{,}095$--$16{,}464$ model calls per 361-task run, Appendix~\ref{app:eval}) under the standard pure-GUI protocol (\texttt{computer\_use} mouse and keyboard actions on screenshots only, without external Bash tools, 100-step cap, scoring raw task rewards across all 361 tasks with errors counted as zero). Table~\ref{tab:exp_osworld_voice} compares six configurations with verified per-domain breakdowns across all ten desktop domains: written-text references \texttt{Qwen4-35B-A3B (Text)} and \texttt{Agent-Venus-35B (Text)}, \texttt{Skydive-Neo-Internal} on the 64-task stratified subset (\texttt{All-64}), and \texttt{Skydive-Neo-OSS}, \texttt{Skydive-Neo-Venus-ZS}, and \texttt{Skydive-Neo-Venus} across all 361 tasks. Because closed-source OpenAI Skydive runs inside an encapsulated commercial product without controllable step budgets, context parity, or per-domain logs, its evaluation carries product-encapsulation bias and is cited solely in prose as an aggregate reference ($\approx 51.76\%$ vs.\ $60.00\%$ 27B text input on the 40-task distortion-free \texttt{Clean-40} subset) rather than entered in Table~\ref{tab:exp_osworld_voice}. Table~\ref{tab:exp_spoken_gui_robust} complements OSWorld-Verified with bridge-objective ablations (hard-CE vs.\ \texttt{CrossLink}-only and joint zero-CE), 24 natural spoken GUI steps, and five adversarial acoustic trials down to $-36.5$\,dBFS quiet and code-switched speech.

\begin{table}[htbp]
  \centering
  \BenchmarkTableFont
  \caption{\textbf{Pure-GUI evaluation across all ten domains of OSWorld-Verified~\cite{xie2024osworld} (361 tasks, $100\%$ zero text leakage on voice runs).} We compare native written-text backbones against full open-weights \textbf{Skydive-Neo-OSS}, 64-task \textbf{Skydive-Neo-Internal}$^{\dagger}$, zero-shot bridge swap (\textbf{Skydive-Neo-Venus-ZS}), and re-aligned bridging (\textbf{Skydive-Neo-Venus}) on Agent-Venus~\cite{venus2026agentvenus}.}
  \label{tab:exp_osworld_voice}
  \begingroup
  \fontsize{7.8}{9.5}\selectfont
  \setlength{\tabcolsep}{3.1pt}
  \renewcommand{\arraystretch}{1.14}
  \resizebox{\linewidth}{!}{%
  \begin{NiceTabular}{@{}>{\raggedright\arraybackslash}p{162pt}ccccccccccc@{}}
  \CodeBefore
    \rowcolor{benchmarktype}{2,5}
    \rowcolor{benchmarkpurple}{7,9}
  \Body
  \toprule
  \textbf{Model / Input \& Bridge Variant} & \BenchHead{\texttt{Code}\\(23)} & \BenchHead{\texttt{OS}\\(24)} & \BenchHead{\texttt{GIMP}\\(26)} & \BenchHead{\texttt{Chrome}\\(46)} & \BenchHead{\texttt{Writer}\\(23)} & \BenchHead{\texttt{VLC}\\(17)} & \BenchHead{\texttt{Calc}\\(47)} & \BenchHead{\texttt{Impress}\\(47)} & \BenchHead{\texttt{TBird}\\(15)} & \BenchHead{\texttt{Multi}\\(93)} & \BenchHead{\textbf{Total}\\(\%) $\uparrow$} \\
  \midrule
  \multicolumn{12}{@{}l}{\hspace{0.4em}\strut\textbf{(a) Frozen VLM Backbones on Written Text Prompts (Pure-GUI Reference, 361 Tasks)}} \\
  Qwen4-35B-A3B (Text Ref.) & 65.22 & 70.83 & 42.31 & 45.57 & 82.46 & 57.66 & 55.32 & 77.73 & 66.67 & 46.89 & 57.86 \\
  Agent-Venus-35B~\cite{venus2026agentvenus} (Text Ref.) & 73.91 & 79.17 & 73.08 & 56.44 & 73.90 & 69.42 & 76.60 & 76.39 & 80.00 & 47.84 & 65.97 \\
  \addlinespace[2pt]
  \multicolumn{12}{@{}l}{\hspace{0.4em}\strut\textbf{(b) Pure-Voice Native CUA Releases and Cross-Backbone Bridge Transfer (Synthesized Voice, 0\% Text)}} \\
  Skydive-Neo-Internal (27B, 64-Task)$^{\dagger}$ & 83.33 & 33.33 & 14.29 & 14.29 & 83.33 & 66.67 & 0.00 & 28.57 & 50.00 & 33.33 & 39.06$^{\dagger}$ \\
  \textbf{Skydive-Neo-OSS (Qwen4-35B, Full Open)} & 65.22 & 62.50 & 38.46 & 47.75 & \textbf{69.56} & \textbf{69.42} & 46.81 & 46.74 & 53.33 & 34.38 & \textbf{48.12} \\
  Skydive-Neo-Venus-ZS (Zero-Shot Swap) & 65.22 & 62.50 & 53.85 & 47.75 & 47.82 & 57.66 & 48.94 & \textbf{52.98} & \textbf{60.00} & \textbf{34.81} & 48.76 \\
  \textbf{Skydive-Neo-Venus (Aligned Bridge)} & \textbf{69.57} & \textbf{70.83} & \textbf{65.38} & \textbf{49.92} & 65.07 & 58.21 & \textbf{63.83} & 51.06 & 53.33 & 29.78 & \textbf{51.94} \\
  \bottomrule
  \end{NiceTabular}%
  }
  \endgroup
  \vspace{2pt}
  {\footnotesize $^{\dagger}$Evaluated on the stratified 64-task subset (\texttt{All-64}, $6$--$7$ tasks/domain, reaching $47.50\%$ Pass@1 and $57.50\%$ Pass@2 on \texttt{Clean-40}). On the identical 64 task IDs under matched 100-step evaluation, \texttt{Skydive-Neo-OSS} scores $43.15\%$ ($+4.09$\,pp, Appendix~\ref{app:results}).}
\end{table}

\begin{table}[htbp]
  \centering
  \BenchmarkTableFont
  \caption{\textbf{Bridge alignment objective ablation, 24-step spoken GUI grounding, and multi-condition acoustic disfluency audit.} Joint zero-CE self-distillation cuts cross-modal KL ($\downarrow$) without hard-CE collapse ($\uparrow$) and preserves coordinate precision across quiet and code-switched speech where streaming ASR cascades fail.}
  \label{tab:exp_spoken_gui_robust}
  \begin{minipage}[t]{0.49\linewidth}
    \vspace{0pt}
    \centering
    \begingroup
    \fontsize{7.8}{9.5}\selectfont
    \setlength{\tabcolsep}{2.8pt}
    \renewcommand{\arraystretch}{1.15}
    \raisebox{-\height}{\resizebox{\linewidth}{!}{%
    \begin{NiceTabular}{@{}>{\raggedright\arraybackslash}p{118pt}ccc@{}}
    \CodeBefore
      \rowcolor{benchmarkpurple}{5}
    \Body
    \toprule
    \textbf{(a) Alignment Objective (27B)} & \BenchHead{Val / GUI\\KL $\downarrow$} & \BenchHead{All-64\\Pass@1 $\uparrow$} & \BenchHead{Clean-40\\P@1 / P@2 $\uparrow$} \\
    \midrule
    Pre-Distill Init (Step 0) & 0.142 / 0.112 & -- & -- \\
    Hard-CE (Action / +\texttt{<think>}) & -- & 17.19 / 15.62\% & 22.50 / 17.50\% \\
    Zero-CE (\texttt{CrossLink} Only) & 0.089 / 0.054 & \textbf{40.62\%} & 45.00\% / -- \\
    \textbf{Skydive-Neo-Internal (Joint)} & \textbf{0.059 / 0.037} & 39.06\% & \textbf{47.50 / 57.50\%} \\
    \bottomrule
    \end{NiceTabular}%
    }}
    \endgroup
  \end{minipage}\hfill
  \begin{minipage}[t]{0.49\linewidth}
    \vspace{0pt}
    \centering
    \begingroup
    \fontsize{7.8}{9.5}\selectfont
    \setlength{\tabcolsep}{2.8pt}
    \renewcommand{\arraystretch}{1.15}
    \raisebox{-\height}{\resizebox{\linewidth}{!}{%
    \begin{NiceTabular}{@{}>{\raggedright\arraybackslash}p{94pt}cccc@{}}
    \CodeBefore
      \rowcolor{benchmarkpurple}{3,6}
    \Body
    \toprule
    \textbf{(b) Spoken GUI (24 Steps)} & \BenchHead{Step\\Acc $\uparrow$} & \BenchHead{Type\\Parity $\uparrow$} & \BenchHead{Median\\Drift $\downarrow$} & \BenchHead{\texttt{AuT}/\texttt{ViT}\\Cos $\uparrow$} \\
    \midrule
    Sequential Bridged Ref. & 87.50\% & 100.0\% & 0.0\,px & 1.000 \\
    \textbf{Skydive-Neo} & \textbf{91.67\%} & \textbf{100.0\%} & \textbf{0.0\,px} & \textbf{0.9999} \\
    \midrule
    \textbf{Acoustic Audit (5 Trials)} & \BenchHead{Human\\Mic $\uparrow$} & \BenchHead{Neural\\TTS $\uparrow$} & \BenchHead{Quiet\\$-36.5$\,dB $\uparrow$} & \BenchHead{Code-\\Switch $\uparrow$} \\
    \midrule
    Streaming ASR (Intent) & 3/5 & 4/5 & -- & 0/1 \\
    \textbf{Skydive-Neo} & \textbf{5/5} & \textbf{5/5} & \textbf{5/5} & \textbf{1/1} \\
    \bottomrule
    \end{NiceTabular}%
    }}
    \endgroup
  \end{minipage}
\end{table}

\paragraph{Results.}
Tables~\ref{tab:exp_osworld_voice} and~\ref{tab:exp_spoken_gui_robust} establish three findings. First, whereas external hard CE turns audio ports into an implicit soft prompt collapsing \texttt{Clean-40} Pass@1 to $17.50\%$--$22.50\%$ (Table~\ref{tab:exp_spoken_gui_robust}a), joint zero-CE self-distillation cuts validation KL by $58.3\%$ ($0.142$ to $0.059$, and $-67.1\%$ to $0.037$ on GUI rollouts at $0.0026$ gate KL), lifting \texttt{Skydive-Neo-Internal} to $47.50\%$ Pass@1 ($57.50\%$ Pass@2, vs.\ $60.00\%$ text and $\approx 51.76\%$ closed-source OpenAI Skydive reference) and preserving $91.67\%$ GUI accuracy ($0.0$\,px drift) across $-36.5$\,dBFS quiet and code-switched speech where ASR outputs \emph{``BELIEVE''} for \emph{``bilibili''} (Table~\ref{tab:exp_spoken_gui_robust}b, Figure~\ref{fig:robustness}b). Second, replacing the private acoustic trunk with our open Qwen3-Omni and long-EMA bridge in \textbf{Skydive-Neo-OSS} lifts matched 100-step \texttt{All-64} from $39.06\%$ to $43.15\%$ ($+4.09$\,pp, Appendix~\ref{app:results}) and reaches \textbf{$48.12\%$ across all 361 pure-GUI tasks} (Table~\ref{tab:exp_osworld_voice}), retaining $83.2\%$ of Qwen4-35B-A3B text capability ($57.86\%$), matching text on \texttt{VS Code} ($65.22\%$), and surpassing text on \texttt{Chrome} ($47.75\%$ vs.\ $45.57\%$) and \texttt{VLC} ($69.42\%$ vs.\ $57.66\%$). Third, \textbf{plugging the trained OSS bridge onto frozen Agent-Venus zero-shot (\texttt{Skydive-Neo-Venus-ZS}) reaches $48.76\%$ ($+0.65$\,pp)}, and zero-CE self-distillation on Agent-Venus (\textbf{\texttt{Skydive-Neo-Venus}}) lifts 361-task voice accuracy to \textbf{$51.94\%$} ($+3.83$\,pp over OSS, reaching $65.38\%$ on \texttt{GIMP} and $63.83\%$ on \texttt{Calc}).

\begin{neonote}
\textbf{Finding 1:} Zero-CE text-teacher self-distillation cuts cross-modal KL by $58.3\%$ and preserves $91.67\%$ spoken GUI accuracy ($0.0$\,px median drift) where ASR cascades fail, enabling full open-weights \texttt{Skydive-Neo-OSS} to reach $48.12\%$ across all 361 pure-GUI tasks of spoken OSWorld-Verified ($83.2\%$ of written-text performance) and transfer cleanly onto frozen Agent-Venus ($48.76\%$ zero-shot, $51.94\%$ re-aligned).
\end{neonote}

Preserving continuous paralinguistic hidden structure alongside text-teacher semantic alignment avoids both mutable backbone drift and brittle speech-to-text hallucinations.

\begin{neonote}
\textbf{Takeaway 1 (Slot-Selective \texttt{CrossLink} Native Voice Architecture):} Matching Skydive in open source demands a native cross-modal model rather than a text-cascade wrapper. Discrete ASR cascades collapse speech into text before the VLM, stripping vocal stress, hesitation pauses, and self-repair boundaries while forcing action hallucinations whenever transcription errs. Bridging a frozen VLM via slot-selective \texttt{CrossLink} ports instead calibrates the action-semantic manifold through text-teacher KL and multi-step hidden alignment while continuous hidden states retain stress and pause cues absent from text, disambiguating hesitant, quiet, or code-switched speech without hallucinations or prior drift.
\end{neonote}

\subsection{Single-Spine Full-Duplex Voice Computer Use}
\label{sec:exp_stage2}

\paragraph{Setup.}
To test live steering beyond turn-locked suites~\cite{xie2024osworld,li2025screenspot,yuan2026osworld2}, we answer \textbf{Q2} on two zero-overlap bilingual benchmarks~\cite{lin2026full}: Skydive-12 (12 scenarios across six duplex regimes) and Skydive-Real-20 (20 live-streaming flows testing hesitation restraint, intra-utterance self-repair, entity correction, mid-task QA with resumption, and takeover stop, Appendix~\ref{app:eval}), alongside live desktop deployment via native macOS (Swift) and Windows (Rust) clients with \texttt{SkydiveHUD}.

\begin{table}[htbp]
  \centering
  \BenchmarkTableFont
  \caption{\textbf{Single-spine full-duplex voice computer use across} Skydive-12, Skydive-Real-20, \textbf{and live desktop deployment.} Interleaving 240\,ms audio slots with screenshots eliminates clock tearing across mid-task overrides, hesitation pauses, side chatter, and 15-step screenshot folding ($\downarrow$).}
  \label{tab:exp_stage2_duplex}
  \begingroup
  \fontsize{7.9}{9.6}\selectfont
  \setlength{\tabcolsep}{3.6pt}
  \renewcommand{\arraystretch}{1.14}
  \resizebox{\linewidth}{!}{%
  \begin{NiceTabular}{@{}>{\raggedright\arraybackslash}p{224pt}ccccc@{}}
  \CodeBefore
    \rowcolor{benchmarktype}{2,6}
    \rowcolor{benchmarkpurple}{4,5,11}
  \Body
  \toprule
  \textbf{Evaluation Suite / Live Desktop Trial} & \BenchHead{Interaction\\Regime} & \BenchHead{Screen\\Pre-Hit $\uparrow$} & \BenchHead{Context\\Change $\downarrow$} & \BenchHead{Voice TTFT /\\EOT Latency $\downarrow$} & \BenchHead{Verified Outcome /\\Step Latency} \\
  \midrule
  \multicolumn{6}{@{}l}{\hspace{0.4em}\strut\textbf{(a) Automated Full-Duplex Voice GUI Suites} (Skydive-12 \& Skydive-Real-20 Streaming Evaluation)} \\
  Skydive-Neo-Internal on Skydive-12 ($\mathrm{TP}=2, k=3$) & 6 Duplex Regimes & 100.0\% & Lossless & -- / \textbf{470.2\,ms} & \textbf{50.0\%} (6/12 pass, 70/70 $<1$\,s) \\
  \textbf{Skydive-Neo-Internal} on Skydive-Real-20 ($\mathrm{TP}=8, k=6$) & 20 Disfluent Flows & 100.0\% & Lossless & 312.6 / 500.3\,ms & 65.0\% (13/20 pass, 270.3\,ms step) \\
  \textbf{Skydive-Neo-OSS} on Skydive-Real-20 ($\mathrm{TP}=2, k=5$) & 20 Disfluent Flows & \textbf{100.0\%} & Lossless & \textbf{277.0 / 462.6\,ms} & \textbf{70.0\%} (14/20 pass, 351.1\,ms step) \\
  \addlinespace[2pt]
  \multicolumn{6}{@{}l}{\hspace{0.4em}\strut\textbf{(b) Physical macOS Live Voice Trials ($1280 \times 720$ at 30\,fps with \texttt{SkydiveHUD}, $\mathrm{TP}=2$)}} \\
  1.\ Multi-Step Sheet Sort, Filter \& Export & Voice Launch (6 steps) & 100.0\% & Unfolded & -- / 840.3\,ms & \texttt{q4\_top.csv} saved \\
  2.\ Side Remark (\emph{``Coffee's cold.\ Go on.''}) & Chatter Resilience (6 steps) & 100.0\% & Goal kept & -- / 856.5\,ms & Ticket completed \\
  3.\ Mid-Export Override to Notes App & Interrupt \& Pivot ($1 \to 5$ steps) & 100.0\% & $<0.1$\,ms swap & -- / 965.3\,ms & Export canceled, note saved \\
  4.\ Long-Horizon Cross-App Workflow & 15-Step Folding (10 folded) & 100.0\% & \textbf{$-48.2\%$} & -- / 944.3\,ms & \textbf{432.9\,ms} server / \textbf{564.7\,ms} Mac \\
  \textbf{Live Physical Mean (All Voice Turns)} & Continuous Full-Duplex & \textbf{100.0\%} & $7{,}102 \to 3{,}680$ & -- / \textbf{887.7\,ms} & \textbf{100.0\%} turns $<1.0$\,s (610.9\,ms step) \\
  \bottomrule
  \end{NiceTabular}%
  }
  \endgroup
\end{table}

\begin{figure}[t]
  \centering
  \includegraphics[width=\textwidth]{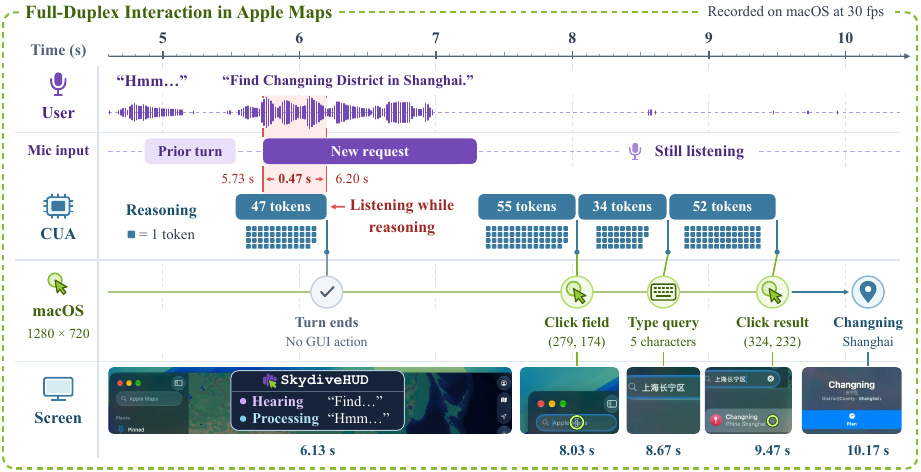}
  \caption{\textbf{Live Full-Duplex Desktop Timeline.} Recorded at 30\,fps on macOS ($1280 \times 720$) in Apple Maps, Skydive-Neo listens while reasoning across a 0.47\,s turn overlap (5.73--6.20\,s), updates \texttt{SkydiveHUD} live, and completes a three-step search workflow within four seconds while staying open to further speech.}
  \label{fig:live_timeline}
\end{figure}

\begin{figure}[t]
  \centering
  \includegraphics[width=\textwidth]{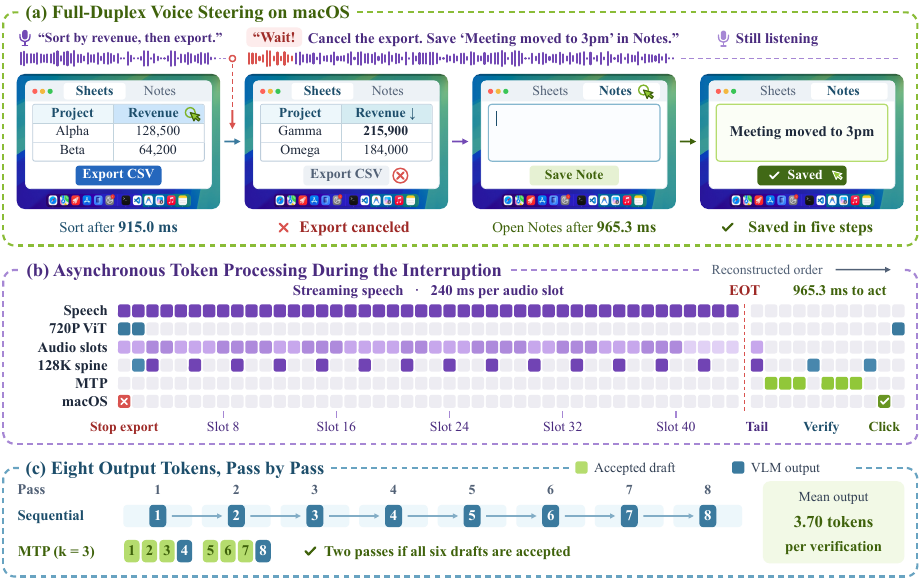}
  \caption{\textbf{Mid-Task Voice Steering and MTP Verification.} \textbf{(a)} On macOS, a spoken override interrupts an active spreadsheet export to open Notes in 965.3\,ms and save the new memo in five steps. \textbf{(b)} Reconstructed asynchronous schedule overlapping 720P \texttt{ViT} pre-encoding and 240\,ms streaming audio slots along the 128K spine before EOT triggers MTP verification. \textbf{(c)} Token commitment trace contrasting eight sequential passes against four-position MTP ($k = 3$) verification averaging 3.70 tokens per pass.}
  \label{fig:steering_mtp}
\end{figure}

\paragraph{Results.}
Interleaving 240\,ms \texttt{<N>} slots with screenshots under 3D M-RoPE eliminates clock tearing across both releases. In 30\,fps Apple Maps control (Figure~\ref{fig:live_timeline}), Skydive-Neo listens while reasoning across a $0.47$\,s overlap ($5.73$--$6.20$\,s) and finishes in four seconds. On Skydive-Real-20 (Table~\ref{tab:exp_stage2_duplex}a), \textbf{Skydive-Neo-OSS lifts task pass rate to $70.0\%$ ($14/20$) at $277.0$\,ms voice TTFT and $462.6$\,ms EOT on two GPUs} (newly passing modal focus recovery and explicit user takeover stop, alongside $95.50\%$ fused EOT recall, $98.49\%$ mid-sentence pause hold, and $99.17\%$ non-speech rejection in standalone duplex audits, Appendix~\ref{app:results}), while \texttt{Skydive-Neo-Internal} scores $65.0\%$ ($13/20$). Across live macOS trials (Table~\ref{tab:exp_stage2_duplex}b, Figure~\ref{fig:robustness}a), every spoken turn triggers sub-second control ($887.7$\,ms Mac mean, $100\%$ screen pre-hits): mid-export overrides (Figure~\ref{fig:steering_mtp}a,b) switch arena state in $<0.1$\,ms to open Notes in $965.3$\,ms, \texttt{reply} filters chatter in $856.5$\,ms, and folding ten screens over 15 steps cuts context by $48.2\%$ ($7{,}102$ to $3{,}680$ tokens) at $432.9$\,ms server latency.

\begin{neonote}
\textbf{Finding 2:} Single-spine 3D-indexed interleaving and gate-preserved duplex scheduling realize an action-state native full-duplex voice CUA free of clock tearing, reaching $70.0\%$ on disfluent Skydive-Real-20 ($277$\,ms TTFT, $463$\,ms EOT on \texttt{Skydive-Neo-OSS}) and supporting sub-second voice pivots ($965$\,ms) and chatter resilience ($857$\,ms) while distant screenshot folding cuts active context by $48.2\%$.
\end{neonote}

Unifying continuous listening, screen perception, and tool execution on one 3D-indexed timeline turns turn-locked GUI policies into steerable collaborators over bounded contexts.

\begin{neonote}
\textbf{Takeaway 2 (Single-Spine Native Full-Duplex Voice CUA):} Synchronizing streaming audio slots with bursty visual-ReAct loops along one interleaved causal spine eliminates dual-backbone clock tearing, turning a frozen VLM agent into an action-state native full-duplex voice CUA steerable mid-task.
\end{neonote}

\subsection{Sub-Second Responsiveness via MTP Distillation and Overlap}
\label{sec:exp_stage3}

\begin{figure}[t]
  \centering
  \includegraphics[width=\textwidth]{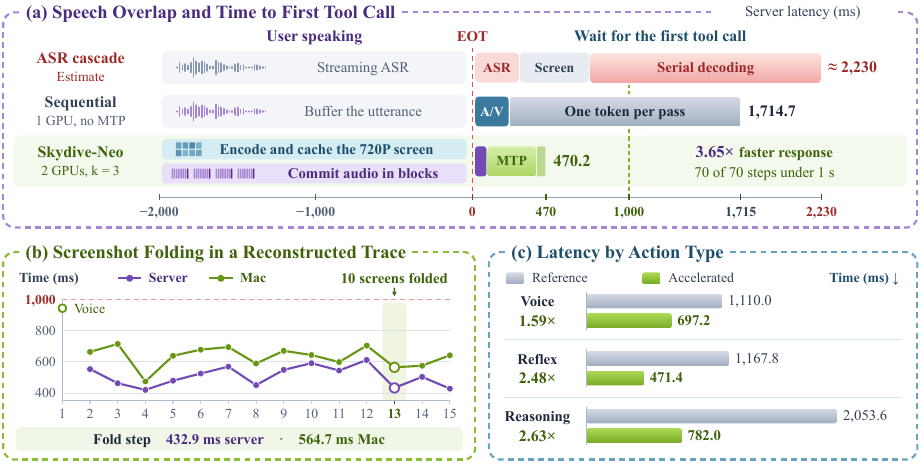}
  \caption{\textbf{Asynchronous Latency Breakdown.} \textbf{(a)} Caching 720P screens and streaming audio blocks during speech plus MTP ($k = 3$) cuts server EOT latency ($\downarrow$) from 1{,}714.7\,ms ($\approx 2{,}230$\,ms for ASR cascades) to 470.2\,ms ($3.65\times$ faster, 70/70 steps $< 1$\,s). \textbf{(b)} Over 15 steps, folding ten distant screenshots sustains 432.9\,ms server (564.7\,ms Mac) latency. \textbf{(c)} Step latency ($\downarrow$) drops $1.59\times$--$2.63\times$ across voice, reflex, and reasoning modes.}
  \label{fig:latency}
\end{figure}

\paragraph{Protocol and Results.}
To answer \textbf{Q3} at $0\%$ visual pruning, Table~\ref{tab:exp_stage3_mtp} evaluates MTP depth $k \in \{0, 2, 3, 5, 6\}$, tensor parallelism ($\mathrm{TP} \in \{1, 2, 8\}$), and speech-overlapped pre-encoding across both releases. In Figure~\ref{fig:latency}a, ASR cascades ($\approx 2{,}230$\,ms) and sequential decoding ($44.5$\,TPS, $1{,}714.7$\,ms) stall after EOT, whereas \texttt{Skydive-Neo-Internal} ($\mathrm{TP}=2, k=3$) commits $3.70$ lossless tokens per pass (Figure~\ref{fig:steering_mtp}c) to reach $208.5$\,TPS and $470.2$\,ms server EOT ($70/70$ steps $<1$\,s), scaling at $\mathrm{TP}=8$ ($k=6$) to $662.6$\,TPS and $312.6$\,ms voice TTFT as joint latent alignment lifts 6-draft acceptance from $61.98\%$ to $69.53\%$ ($5.13$ tokens/pass). On \textbf{Skydive-Neo-OSS} ($\mathrm{TP}=2, k=5$, Table~\ref{tab:exp_stage3_mtp}b), keeping Qwen4-35B-A3B frozen preserves \textbf{$82.14\%$ native 5-draft acceptance ($402.6$\,TPS, $277.0$\,ms voice TTFT, $462.6$\,ms EOT)}, whereas Agent-Venus's backbone fine-tuning without MTP re-distillation drops 5-draft acceptance to $29.79\%$ ($199.5$\,TPS, $686.1$\,ms follow-up steps).

\begin{table}[htbp]
  \centering
  \BenchmarkTableFont
  \caption{\textbf{Lossless inference acceleration and latent-speculative synergy.} Speech-overlapped pre-encoding and MTP cut latency ($\downarrow$) across $\mathrm{TP}=2$ and $\mathrm{TP}=8$, while preserving frozen backbone alignment sustains high draft acceptance ($\uparrow$).}
  \label{tab:exp_stage3_mtp}
  \begingroup
  \fontsize{7.9}{9.6}\selectfont
  \setlength{\tabcolsep}{3.5pt}
  \renewcommand{\arraystretch}{1.14}
  \resizebox{\linewidth}{!}{%
  \begin{NiceTabular}{@{}>{\raggedright\arraybackslash}p{208pt}cccccc@{}}
  \CodeBefore
    \rowcolor{benchmarktype}{2,8}
    \rowcolor{benchmarkpurple}{7,11,12}
  \Body
  \toprule
  \textbf{Serving Configuration (0\% Visual Pruning)} & \BenchHead{Decode\\TPS $\uparrow$} & \BenchHead{Accept /\\Tok/Verify $\uparrow$} & \BenchHead{Voice TTFT /\\EOT to Tool $\downarrow$} & \BenchHead{GUI Step\\Latency $\downarrow$} & \BenchHead{Steps\\$<1.0$\,s $\uparrow$} & \BenchHead{Benchmark\\Pass $\uparrow$} \\
  \midrule
  \multicolumn{7}{@{}l}{\hspace{0.4em}\strut\textbf{(a) Reflex Desktop Serving Ladder on} Skydive-12 \textbf{(\texttt{Skydive-Neo-Internal} 27B, 1--2 GPUs, Non-Thinking)}} \\
  Streaming ASR + 27B Cascade (Est.) & 44.5 & -- / 1.00 & -- / $\approx 2{,}230$\,ms & -- & 0.0\% & -- \\
  Sequential Bridged 27B (1 GPU, No MTP) & 44.5 & -- / 1.00 & -- / 1{,}714.7\,ms & 1{,}558.7\,ms & 0.0\% & 50.0\% (6/12) \\
  Post-Hoc MTP (1 GPU, $k = 3$) & 80.3 & 90.51\% / \textbf{3.70} & -- / 1{,}059.1\,ms & 868.2\,ms & 70.0\% & 50.0\% (6/12) \\
  Post-Hoc MTP + Overlap ($\mathrm{TP}=2, k = 2$) & 180.7 & \textbf{92.83\%} / 2.86 & -- / 516.4\,ms & 410.0\,ms & \textbf{100.0\%} & 50.0\% (6/12) \\
  \textbf{Skydive-Neo-Internal ($\mathrm{TP}=2, k = 3$ + Overlap)} & \textbf{208.5} & 89.33\% / \textbf{3.70} & -- / \textbf{470.2\,ms} & \textbf{359.7\,ms} & \textbf{100.0\%} & \textbf{50.0\% (6/12)} \\
  \addlinespace[2pt]
  \multicolumn{7}{@{}l}{\hspace{0.4em}\strut\textbf{(b) Live-Streaming Scaling on} Skydive-Real-20 \textbf{(Internal $\mathrm{TP}=8$ Deliberative vs.\ OSS \& Venus $\mathrm{TP}=2$ Native MTP)}} \\
  Internal $\mathrm{TP}=2$ Streaming Baseline ($k = 3$) & 227.0 & 82.93\% / 3.47 & 511.2 / 1{,}028.0\,ms & 611.0\,ms & 95.0\% & 65.0\% (13/20) \\
  Internal $\mathrm{TP}=8$ + P2P ($k = 6$, \texttt{CrossLink}-Only) & 649.9 & 61.98\% / 4.68 & 315.9 / 508.5\,ms & \textbf{255.2\,ms} & 100.0\% & 65.0\% (13/20) \\
  \textbf{Skydive-Neo-Internal ($\mathrm{TP}=8, k = 6$, Joint Distill.)} & \textbf{662.6} & 69.53\% / \textbf{5.13} & 312.6 / 500.3\,ms & 270.3\,ms & \textbf{100.0\%} & 65.0\% (13/20) \\
  \textbf{Skydive-Neo-OSS ($\mathrm{TP}=2, k = 5$, Native MTP)} & 402.6 & \textbf{82.14\%} / 4.93 & \textbf{277.0 / 462.6\,ms} & 351.1\,ms & \textbf{100.0\%} & \textbf{70.0\% (14/20)} \\
  Skydive-Neo-Venus ($\mathrm{TP}=2, k = 5$, Unaligned MTP) & 199.5 & 29.79\% / 2.49 & 190.9 / 459.6\,ms & 686.1\,ms & 85.5\% & \textbf{70.0\% (14/20)} \\
  \bottomrule
  \end{NiceTabular}%
  }
  \endgroup
\end{table}

\begin{neonote}
\textbf{Finding 3:} Speech-overlapped pre-encoding and MTP speculation achieve Skydive-class responsiveness with zero accuracy loss: \texttt{Skydive-Neo-OSS} reaches $402.6$\,TPS, $277$\,ms voice TTFT, and $463$\,ms EOT on two GPUs via $82.14\%$ native 5-draft acceptance (vs.\ $29.79\%$ when backbone fine-tuning desynchronizes the draft head), while \texttt{Skydive-Neo-Internal} reaches $208.5$\,TPS ($470$\,ms EOT) at $\mathrm{TP}=2$ and $662.6$\,TPS ($313$\,ms TTFT) at $\mathrm{TP}=8$.
\end{neonote}

Tighter audio-to-text latent alignment thus compounds with overlapped pre-encoding and multi-token verification to deliver closed-system speed without touching VLM weights.

\begin{neonote}
\textbf{Takeaway 3 (Post-Hoc MTP Speculation and Streaming Overlap for Skydive-Class Speed):} Unlike discrete ASR-text harnesses that stall until utterance completion and decode GUI actions token by token, coupling continuous \texttt{CrossLink} audio ports with a post-hoc distilled MTP speculative organ and speech-overlapped pre-encoding delivers lossless sub-second responsiveness without modifying frozen VLM or bridge weights.
\end{neonote}

\subsection{Orthogonal Multi-Organ Composition}
\label{sec:exp_stage4}

\begin{figure}[t]
  \centering
  \includegraphics[width=\textwidth]{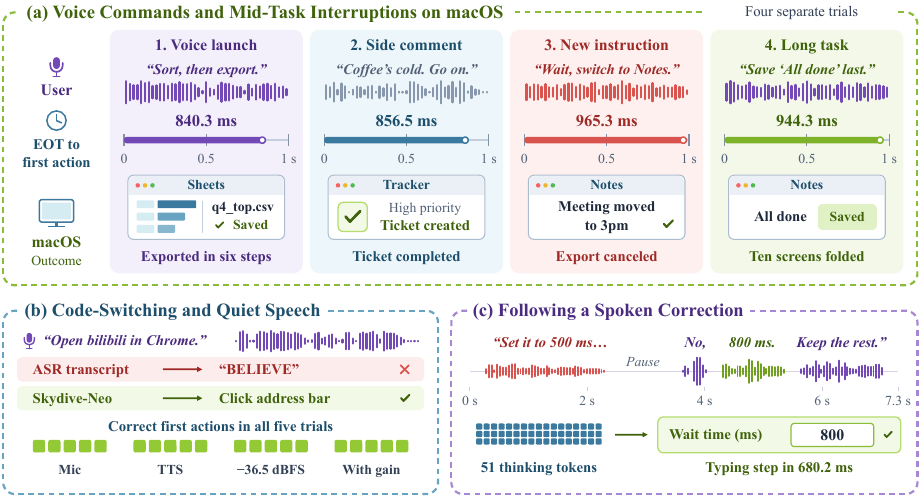}
  \caption{\textbf{Full-Duplex Robustness and Call Trace.} \textbf{(a)} Four live macOS trials keep physical EOT-to-action latency ($\downarrow$) below 1\,s across voice launch (840.3\,ms), side chatter (856.5\,ms), mid-task pivot (965.3\,ms), and 15-step folding (944.3\,ms). \textbf{(b)} Native \texttt{CrossLink} audio ports resolve code-switched speech where streaming ASR misrecognizes the target and pass all five trials across human mic, TTS, $-36.5$\,dBFS quiet speech, and adaptive gain. \textbf{(c)} Micro-reasoning (51 tokens) resolves an in-utterance spoken correction in 680.2\,ms.}
  \label{fig:robustness}
\end{figure}

\paragraph{Cross-Organ Composition Across Cognitive Modes.}
Addressing \textbf{Q4}, Table~\ref{tab:exp_stage4_orthogonality} tests whether \texttt{CrossLink} ports, \texttt{<think>} micro-reasoning ($70.9$ mean tokens), and Stage~III MTP compose cleanly across 24 spoken GUI steps (Appendix~\ref{app:results}). Because Stage~III freezes VLM, \texttt{ViT}, and audio-bridge weights ($\Delta W = 0$, cosine $0.9999$ on \texttt{AuT} and $1.000$ on \texttt{ViT}), \textbf{attaching MTP speeds up reflex and deliberative modes by $2.48\times$--$2.63\times$ with zero cross-organ drift} (Figure~\ref{fig:latency}c): reflex latency drops to $471.4$\,ms ($91.67\%$ accuracy, $0.0$\,px drift), while deliberative mode holds $83.33\%$ accuracy at $782.0$\,ms and resolves an in-utterance correction (\emph{``Set it to 500\,ms\dots\ No, 800\,ms''}, $51$ thinking tokens) in $680.2$\,ms (Figure~\ref{fig:robustness}c).

\begin{table}[htbp]
  \centering
  \BenchmarkTableFont
  \caption{\textbf{Orthogonal composition of \texttt{CrossLink} audio bridging, controllable micro-reasoning, and post-hoc MTP acceleration.} Attaching the Stage~III MTP organ introduces zero backbone or bridge weight drift ($\Delta W = 0$) and accelerates both reflex and deliberative execution ($\downarrow$) while preserving 24-step GUI accuracy.}
  \label{tab:exp_stage4_orthogonality}
  \begingroup
  \fontsize{8}{9.7}\selectfont
  \setlength{\tabcolsep}{3.6pt}
  \renewcommand{\arraystretch}{1.15}
  \resizebox{\linewidth}{!}{%
  \begin{NiceTabular}{@{}>{\raggedright\arraybackslash}p{174pt}cccccc@{}}
  \CodeBefore
    \rowcolor{benchmarktype}{2,5}
    \rowcolor{benchmarkpurple}{4,7}
  \Body
  \toprule
  \textbf{Organ Composition \& Cognitive Mode} & \BenchHead{Weight\\Drift $\Delta W$} & \BenchHead{Mean\\\texttt{<think>}} & \BenchHead{24-Step\\GUI Acc $\uparrow$} & \BenchHead{Median\\Drift $\downarrow$} & \BenchHead{Voice EOT\\Latency $\downarrow$} & \BenchHead{Mid-Step\\Latency $\downarrow$} \\
  \midrule
  \multicolumn{7}{@{}l}{\hspace{0.4em}\strut\textbf{(a) Reflex Execution Mode (\texttt{non-thinking}, Instant GUI Control)}} \\
  \texttt{CrossLink} Audio Organ Only (Sequential) & 0.0 & 0.0 tok & 87.50\% (21/24) & 0.0\,px & 1{,}110.0\,ms & 1{,}167.8\,ms \\
  \textbf{+ Post-Hoc MTP Organ ($k = 3$, Composed)} & 0.0 & 0.0 tok & \textbf{91.67\%} (22/24) & \textbf{0.0\,px} & \textbf{697.2\,ms} ($1.59\times$) & \textbf{471.4\,ms} ($2.48\times$) \\
  \addlinespace[2pt]
  \multicolumn{7}{@{}l}{\hspace{0.4em}\strut\textbf{(b) Deliberative Micro-Reasoning Mode (\texttt{<think>} Enabled, 100-Token Budget for Ambiguity \& Self-Correction)}} \\
  \texttt{CrossLink} + Micro-Reasoning (Sequential) & 0.0 & 70.9 tok & 83.33\% (20/24) & 1.0\,px & 2{,}098.1\,ms & 2{,}053.6\,ms \\
  \textbf{+ Post-Hoc MTP Organ ($k = 3$, Composed)} & 0.0 & 70.9 tok & \textbf{83.33\%} (20/24) & \textbf{1.0\,px} & \textbf{1{,}132.7\,ms} ($1.85\times$) & \textbf{782.0\,ms} ($2.63\times$) \\
  \bottomrule
  \end{NiceTabular}%
  }
  \endgroup
\end{table}

\begin{neonote}
\textbf{Finding 4:} \texttt{CrossLink} audio bridging, controllable micro-reasoning, and MTP acceleration compose orthogonally on one frozen anchor with zero cross-organ drift or Skydive-12 drop, switching cleanly between 471\,ms reflex control and sub-second deliberative self-correction.
\end{neonote}

\subsection{Discussion}
\label{sec:exp_discussion}

\begin{figure}[t!]
  \centering
  \includegraphics[width=\textwidth]{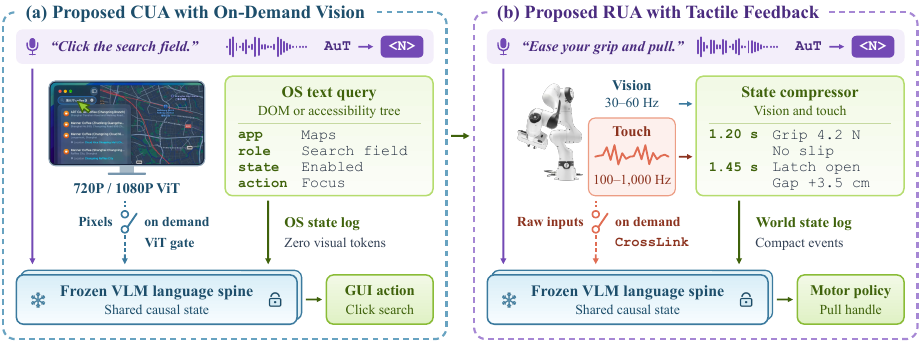}
  \caption{\textbf{Asynchronous CUA and RUA Schedules.} \textbf{(a)} Proposed CUA schedule pairing continuous \texttt{AuT} voice slots with zero-visual-token OS text queries (DOM or accessibility trees) while gating high-resolution \texttt{ViT} encoding on demand for vision-dependent actions. \textbf{(b)} Proposed RUA extension compressing 30--60\,Hz vision and 100--1{,}000\,Hz tactile streams into compact symbolic world-state logs with on-demand raw \texttt{CrossLink} sensory access for contact-rich motor control.}
  \label{fig:async_cua_rua}
\end{figure}

\subsubsection{A Differentiable Latent Harness for Tactile and Multi-Organ Growth Toward RSI}
\label{sec:disc_harness_rsi}

Across Stages~I--III, our results challenge a prevailing assumption in multimodal scaling: why force a language or vision-language backbone to swallow every continuous signal into mutable weights when perceptual, reasoning, and motor modules operate on distinct inductive biases and clocks? Discrete text harnesses~\cite{khattab2023dspy,yuksekgonul2024textgrad} protect post-trained weights only by discretizing rich sensory states into lossy text bottlenecks that sever gradients. Because frozen projections backpropagate exact Jacobian-transpose input gradients while executing unmasked circuits bit-for-bit (Equation~\ref{eq:invariance}), \texttt{CrossLink} acts instead as a \textbf{differentiable latent harness}~\cite{yu2026skydiveduobridgedont}, forming a continuous neural bus where streaming audio (\texttt{CrossLink}), vision (\texttt{ViT}), and speculative drafting (\texttt{MTP}) compose with zero mutual drift (Table~\ref{tab:exp_stage4_orthogonality}). The same frozen-anchor principle extends naturally from digital desktops to generative world-action circuits~\cite{wan2025wan,wang2026openwam,you2026affordancewam,shen2026ld4wam,gong2026vision} and physical manipulation, where bridging high-frequency \emph{tactile} organs ($100$--$1{,}000$\,Hz visuotactile force and slip sensors~\cite{huang2025tactile,bi2026vla}) injects local contact dynamics invisible to cameras without perturbing semantic planning. Much like biological evolution, which never overwrites conserved cortical circuits to evolve a sharper receptor or faster reflex, frozen foundation organs provide conserved anchors for new capabilities. Whereas current recursive self-improvement (RSI) and self-evolving embodied frameworks~\cite{zhang2026darwin,huang2026levels,yang2026towards} mutate external code or prompts around static model capacity, treating validated backbones as drift-free evolutionary anchors enables \emph{growable} models via \emph{next-organ prediction}: an AI diagnosing where its existing parameters saturate or lack sensory resolution can synthesize and differentiably bridge a new specialist organ without regressing prior intelligence.

\begin{neonote}
\textbf{Takeaway 4 (A Differentiable Latent Harness for Tactile and Multi-Organ Growth Toward RSI):} Replacing discrete text harnesses with a differentiable latent harness treats validated foundation models as frozen anchors for plug-and-play \texttt{CrossLink} audio, visual, MTP acceleration, and emerging sensory organs such as high-frequency tactile modules, charting a composable path toward anchored \emph{next-organ prediction} for recursive self-improvement (RSI).
\end{neonote}

\subsubsection{Subjective Modality Asynchrony in CUAs and Symbolic World-State Logs in RUAs}
\label{sec:disc_async_rua}

Decoupling dedicated \texttt{<N>} voice slots from visual tokens along our causal spine also illuminates a two-level architectural roadmap from digital desktops to physical robots (Figure~\ref{fig:async_cua_rua}). At the first level, for a digital native full-duplex voice CUA, full-duplex interaction itself need not bind every turn to heavy visual encoding. Across everyday GUI workflows, many actions such as focusing input fields, reading widget states, or executing file operations can be resolved directly through fast OS-level text inspection (DOM, accessibility trees, or system \texttt{grep}) with zero visual tokens~\cite{zhang2025ufo2,song2026coact}, whereas spatial layouts and custom canvases genuinely require high-resolution \texttt{ViT} perception~\cite{li2025screenspot,yu2026groundingpi,wei2026zoomlynx,yu2026codingdino}. Running continuous \texttt{AuT} voice streams in parallel with lightweight OS state logs while waking \texttt{ViT} grounding \emph{subjectively and asynchronously} through an on-demand gate (Figure~\ref{fig:async_cua_rua}a) avoids redundant pixel prefill, representing a plausible engineering principle behind closed systems like Skydive that Skydive-Neo natively accommodates for our next stage of scaling. At the second level, extending native full-duplex voice agency to contact-rich robot-use agents (RUAs) across dexterous manipulation, whole-body loco-manipulation, counterfactual skill coordination, and autonomous driving~\cite{intelligence2025pi_,yu2026affordancevla,wu2026sugar,zhou2026roboaware,ye2026augustus} confronts an even starker rate gap between language, $30$--$60$\,Hz video, and $100$--$1{,}000$\,Hz touch~\cite{huang2025tactile,bi2026vla}, where retaining raw frames at every step would rapidly flood context. Mirroring how a CUA reads compact OS system logs, we outline a two-tier RUA schedule (Figure~\ref{fig:async_cua_rua}b) whose state compressor continuously distills dense vision and tactile pulses into compact, OS-log-like symbolic language world-state logs (such as timestamped grip force, slip status, and latch gap) along the frozen language spine while gating raw \texttt{CrossLink} sensory latents on demand during delicate contact transitions.

\begin{neonote}
\textbf{Takeaway 5 (Subjective Modality Asynchrony in CUAs and Symbolic State Logs in RUAs):} For digital native full-duplex voice CUAs, full-duplex responsiveness need not bind every cycle to heavy vision encoding, because running continuous voice streams in parallel with direct OS-level text \texttt{grep} while invoking \texttt{ViT} visual grounding subjectively and asynchronously only for vision-gated tasks offers an elegant architectural principle (one we hypothesize behind closed systems like Skydive and natively support for future scaling in Skydive-Neo). Extending native full-duplex agency to contact-rich robot-use agents (RUAs) analogously calls for compressing dense, high-frequency visual and tactile streams into OS-log-like symbolic language state logs to maintain physical world state along the frozen language spine.
\end{neonote}

\section{Conclusion}
\label{sec:conclusion}

We presented \textbf{Skydive-Neo}, an open-source native full-duplex voice computer-use agent serving as an open-source alternative to OpenAI's closed-source Skydive and a model-level technical reference across full open-weights (\texttt{Skydive-Neo-OSS}) and 27B (\texttt{Skydive-Neo-Internal}) releases with native macOS and Windows clients. Built on frozen VLMs without backbone mutation or text cascades, Skydive-Neo jointly distills causal audio adapters and slot-selective \texttt{CrossLink} ports via zero-CE text-teacher alignment, calibrating action semantics while retaining vocal stress and pause cues in hidden states and transferring across frozen backbones. Interleaving audio slots with screenshots and folding along one 128K causal spine eliminates clock tearing for live voice steering, while native or post-hoc MTP and speech-overlapped pre-encoding deliver lossless sub-second speed. Treating frozen backbones as anchors on a differentiable latent harness charts a path to tactile organs, subjective CUA asynchrony, symbolic RUA logs, and anchored recursive self-improvement.

\section*{AI Use Statement}

In this work, we used generative AI tools to assist with code development, polish the writing, and prepare several figures. We also used speech synthesis models to convert written benchmark instructions into spoken waveforms for diagnostic voice evaluation. We did not use generative AI tools to conceive the research ideas or methodology, design or interpret the experiments, or formulate the scientific conclusions of the paper. All AI-assisted outputs were reviewed by the authors, who take full responsibility for the final text, claims, evaluation artifacts, and released code of this work.

\section*{Ethics Statement}

This work does not involve human-subject studies. All pretrained foundation models, datasets, and desktop evaluation benchmarks used in this work were obtained from publicly available or appropriately licensed sources under their respective licenses. Automated desktop evaluations ran inside isolated virtual machines or sandboxed local desktop environments without accessing private user files, personal credentials, or production accounts, and no physical robots or autonomous vehicles were deployed in our experiments. Skydive-Neo is developed as an open-source full-duplex voice computer-use research prototype incorporating safety-tiered confirmation gates before irreversible operating-system actions rather than claiming unattended commercial readiness. We encourage permission sandboxing, safety evaluation, and human oversight before real-world GUI agent deployment, and the authors declare no conflicts of interest.

\section*{Reproducibility Statement}

We publicly release the unified dual-architecture codebase (\texttt{-{}-arch oss} and \texttt{-{}-arch internal}), complete public inference weights for \texttt{Skydive-Neo-OSS} (bridge, streaming \texttt{AuT}, Qwen3-Omni Thinker prefix, \texttt{CAM++}, and Qwen4-35B-A3B), public VLM, bridge, and MTP weights for \texttt{Skydive-Neo-Internal} (excluding only its proprietary 15B acoustic trunk), native macOS (Swift/C++) and Windows (Rust/Slint) desktop clients, and the Skydive-12 and Skydive-Real-20 evaluation suites. Stream formulation, non-audio invariance, dual-release architectures, and module specifications appear in Sections~\ref{sec:method_overview}--\ref{sec:method_arch} and Appendix~\ref{app:impl_arch}. Paralinguistic zero-CE self-distillation, two-stage OSS bridge training, self-chained MTP distillation, and the multi-slot streaming verification engine are detailed in Section~\ref{sec:method_train_infer} and Appendices~\ref{app:impl_optim}--\ref{app:impl_engine}. Pure-GUI OSWorld-Verified, Skydive-12, Skydive-Real-20, and acoustic audit protocols are documented in Appendices~\ref{app:eval_skydive12}--\ref{app:eval_osworld}, with matched 64-task comparisons, duplex endpointing probes, multi-GPU ablations, and visual coordinate analyses in Appendices~\ref{app:res_osworld}--\ref{app:res_qual} and~\ref{app:coords}.

\section*{Research Scope, Data Use, and Institutional Disclaimer}

This work originated from exploratory academic research undertaken by the project leader Qize Yu during their internship at XPeng Inc. The project was conducted exclusively for scientific investigation and academic publication and does not involve commercial applications, product development, or commercial deployment. All data used in this project were used solely for academic research and maintained under strict segregation from the company's commercial model development and deployment activities. No project data were used to train, fine-tune, evaluate, or otherwise support commercial models, products, or services. Internal legal review of the dataset materials was completed on December 21, 2026. This work neither uses nor discloses business data containing users' private or personally identifiable information. The research-only scope described here does not modify or supersede the applicable terms and licenses of the source datasets.

The views, methods, findings, and conclusions presented in this paper are solely those of the authors and do not represent the official positions, technical direction, product roadmap, or commercial commitments of XPeng Inc. The company's support for this academic research should not be construed as an endorsement of any commercial application, nor do these findings or their publication constitute a claim of readiness, safety, or suitability for commercial deployment.

\FloatBarrier
\bibliographystyle{unsrtnat}
\bibliography{main}

\clearpage
\beginappendix
\suppressfloats[t]
\setlength{\parskip}{4pt plus 0.5pt minus 0.5pt}
\label{app:appendix}
\ifdefined\BenchmarkTableFont\else
\newcommand{\BenchmarkTableFont}{\normalfont}
\newcommand{\BenchHead}[1]{\begin{tabular}{@{}c@{}}#1\end{tabular}}
\colorlet{benchmarktype}{black!8}
\definecolor{benchmarkpurple}{HTML}{F5F1FA}
\definecolor{benchmarkgreen}{HTML}{F0F3E8}
\fi

\section{Implementation Details}
\label{app:impl}

\subsection{Architectural Formulations and Module Specifications}
\label{app:impl_arch}

\paragraph{Causal Audio Adapter and Slot-Selective \texttt{CrossLink} Formulation.}
Table~\ref{tab:supp_arch} summarizes all frozen foundation modules and trainable bridge or speculative organs in \textbf{Skydive-Neo}. Incoming 16\,kHz mono waveforms are processed causally by our frozen 24-layer streaming audio encoder (\texttt{AuT}) and temporal slot adapter at a fixed stride of $\Delta\tau = 240$\,ms per speech slot $t \in \mathcal{S}_{\text{aud}}$. Each 240\,ms frame traverses the frozen 15B Mixture-of-Experts (MoE) acoustic-semantic encoder alongside a causal 240\,ms speaker-prosody extractor~\cite{wang2023cam++}. Rather than connecting raw acoustic states directly to the frozen 64-layer, 27B hybrid VLM ($d = 5{,}120$, alternating 48 Gated DeltaNet~\cite{yang2025gated} linear-attention blocks with 16 full causal self-attention blocks at $\mathcal{I}_{\text{FA}} = \{3, 7, \dots, 63\}$), a 16-station causal audio adapter aggregates multi-depth acoustic representations and speaker-prosody features into 16 aligned slot vectors $\{s_t^{(k)}\}_{k=1}^{16}$ plus a Layer-0 summary vector $s_t^{(0)}$. Jointly distilling this causal adapter with \texttt{CrossLink} ports~\cite{yu2026skydiveduobridgedont} refines acoustic-prosodic features with zero added runtime latency.

At the VLM boundary, dedicated audio placeholder slots (\texttt{<N>}) start from a learned slot base embedding $e_{\text{slot}} \in \mathbb{R}^{d}$ and receive a rank-$r$ ($r = 192$) Layer-0 residual $h_t^{(0)} = e_t + \mu_t B_0(A_0 s_t^{(0)})$, allowing the initial three \texttt{GDN} blocks ($l \in \{0, 1, 2\}$) to integrate spoken context before the first full-attention block. At each full-attention station $l_k = 4k - 1 \in \mathcal{I}_{\text{FA}}$ ($k \in \{1, \dots, 16\}$), let $n_t^{(l_k)}$ and $\tilde{n}_t^{(l_k)}$ denote the pre-attention and pre-FFN normalized VLM states, and let $o_t^{(l_k)}$ denote the attention-head context vector prior to output projection. Beyond query, key, and value ports (Equation~\ref{eq:crosslink}), rank-$r$ residuals couple the output and SwiGLU projections ($0.43\%$ VLM ports):
\begin{equation}
\begin{gathered}
y_{\text{attn}, t}^{(l_k)} = W_o^{(l_k)} o_t^{(l_k)} + \mu_t B_o^{(l_k)} \bigl(A_o^{(l_k)} s_t^{(k)}\bigr), \\
g_t^{(l_k)} = W_g^{(l_k)} \tilde{n}_t^{(l_k)} + \mu_t B_g^{(l_k)} \bigl(A_{\text{ffn}}^{(l_k)} s_t^{(k)}\bigr), \qquad
u_t^{(l_k)} = W_u^{(l_k)} \tilde{n}_t^{(l_k)} + \mu_t B_u^{(l_k)} \bigl(A_{\text{ffn}}^{(l_k)} s_t^{(k)}\bigr),
\end{gathered}
\label{eq:supp_crosslink_full}
\end{equation}
where all target up-projections $B_{(\cdot)}$ are initialized identically to zero~\cite{hu2021lora,zhang2023adding}. Whenever $\mu_t = 0$ (all system, visual, \texttt{<think>}, and tool-action tokens), every additive branch vanishes identically ($\Delta = 0$), preserving the bit-exact activation geometry of the frozen VLM~\cite{ping2026longact}.

\paragraph{Skydive-Neo-OSS Full Open-Weights Formulation.}
To enable reproducible deployment without proprietary acoustic weights, \textbf{Skydive-Neo-OSS} pairs a 32-layer streaming \texttt{AuT} ($0.65$B, emitting three $2{,}048$-dimensional frames per $240$\,ms slot and 16 odd-layer taps $\{1, 3, \dots, 31\}$) with the frozen 24-layer Qwen3-Omni Thinker prefix~\cite{xu2025qwen3} (exposing 16 multi-depth taps $\{1, 2, 4, 5, 7, 8, 10, 11, 13, 14, 16, 17, 19, 20, 22, 23\}$) and causal \texttt{CAM++}~\cite{wang2023cam++} ($1{,}024$-d), forming a normalized $13{,}312$-d top acoustic-prosodic summary. Each of the 16 causal adapter stations ($d_{\text{ada}} = 512$, FFN width $1{,}536$, $352.6$M total) fuses its paired Thinker tap, \texttt{AuT} tap, and speaker features ($11{,}008$-d) through an inter-station vertical residual highway, a 3-slot ($720$\,ms) causal depthwise convolution, and an $\mathcal{O}(\log L)$ parallel-scan per-utterance causal exponential moving average (long-EMA) with zero cross-utterance bleed. At the frozen 40-layer Qwen4-35B-A3B VLM ($d = 2{,}048$, alternating 30 \texttt{GDN} linear-attention blocks with 10 full-attention blocks at $\{3, 7, \dots, 39\}$), dedicated \texttt{<N>} slots receive zero-initialized Layer-0 and per-layer embedding (\texttt{PLE}, $2{,}304 \to 256 \to 2{,}048$) entrance residuals, while 16 rank-$384$ \texttt{CrossLink} stations ($181.8$M, $0.52\%$ of 35B VLM parameters) inject at layers $\{1, 3, 5, 7, 11, 13, 15, 19, 21, 23, 27, 29, 31, 35, 37, 39\}$ (coupling QKV, output, and MoE pre/post projections on the 10 full-attention layers, and output plus MoE projections on the 6 \texttt{GDN} layers). A two-layer causal acoustic outpost and brain-side semantic gate ($18.8$M) jointly predict EOT, mid-sentence pause hold, non-speech rejection, and target-speaker barge-in. Two-stage OSS bridge training warms up audio comprehension in Stage~1 before running paired 128K zero-CE teacher-student distillation in Stage~2, while native macOS (Swift~6/C++20) and Windows x64 (Rust/Slint) clients connect via \mbox{\texttt{-{}-arch oss}} or \mbox{\texttt{-{}-arch internal}}.

\begin{table}[htbp]
  \centering
  \BenchmarkTableFont
  \caption{\textbf{Module specifications across Skydive-Neo-OSS and Skydive-Neo-Internal.} All perceptual encoders and hybrid VLMs remain frozen ($\Delta W = 0$), while Stage~I/II bridge alignment adds zero inference layers on non-audio tokens and Stage~III uses native ($k = 5$) or post-hoc ($k \in \{3, 6\}$) MTP drafting.}
  \label{tab:supp_arch}
  \begingroup
  \fontsize{7.7}{9.4}\selectfont
  \setlength{\tabcolsep}{3.4pt}
  \renewcommand{\arraystretch}{1.14}
  \resizebox{\linewidth}{!}{%
  \begin{NiceTabular}{@{}>{\raggedright\arraybackslash}p{126pt}>{\raggedright\arraybackslash}p{138pt}>{\raggedright\arraybackslash}p{134pt}>{\raggedright\arraybackslash}p{82pt}@{}}
  \CodeBefore
    \rowcolor{benchmarktype}{2,7}
    \rowcolor{benchmarkpurple}{8,9,11}
  \Body
  \toprule
  \textbf{Subsystem / Organ} & \textbf{Skydive-Neo-OSS (Full Open)} & \textbf{Skydive-Neo-Internal (27B)} & \textbf{Training Status} \\
  \midrule
  \multicolumn{4}{@{}l}{\hspace{0.4em}\strut\textbf{(a) Frozen Multimodal Perceptual and Reasoning Foundation Anchors ($\Delta W = 0$)}} \\
  Streaming Audio Frontend (\texttt{AuT}) & 32 causal blocks ($0.65$B, 16 odd taps) & 24 causal blocks + slot adapter & Frozen ($\Delta W = 0$) \\
  Acoustic-Semantic \& Prosody Trunk & 24L Qwen3-Omni Thinker + \texttt{CAM++} & 15B MoE encoder + \texttt{CAM++}~\cite{wang2023cam++} & Frozen ($\Delta W = 0$) \\
  High-Resolution Vision Encoder (\texttt{ViT}) & Qwen4 \texttt{ViT} ($2 \times 2$ merge, $32$\,px/tok) & 27 blocks ($2 \times 2$ merge, 720P/1080P) & Frozen ($\Delta W = 0$) \\
  Central Hybrid VLM Spine & 40L Qwen4-35B-A3B (30 \texttt{GDN}+10 FA) & 64L 27B VLM (48 \texttt{GDN}+16 FA, $d=5{,}120$) & Frozen ($\Delta W = 0$) \\
  \addlinespace[2pt]
  \multicolumn{4}{@{}l}{\hspace{0.4em}\strut\textbf{(b) Slot-Selective Bridge Pathway (Stage I/II) and Speculative Drafting Organ (Stage III)}} \\
  16-Station Causal Audio Adapter & $d_{\text{ada}}=512$, 3-slot conv + long-EMA ($352.6$M) & 16 causal layers + tap fusion ($0.98$B) & Jointly distilled \\
  Layer-0 / \texttt{PLE} + 16-Station \texttt{CrossLink} & $r_{\text{ple}}=256$, $r=384$ ($181.8$M, $0.52\%$) & Layer-0 + 16 FA, $r=192$ ($187.4$M, $0.43\%$) & Jointly distilled \\
  Turn-Taking \& Duplex Heads & 2L acoustic outpost + brain gate ($18.8$M) & Linear EOT \& speaker heads ($\mathrm{KL}=0.0026$) & Duplex / gate reg. \\
  Speculative Drafting Organ (MTP) & Frozen native Qwen4 MTP head ($k = 5$) & Native or self-chained MTP ($424.7$M, $k \in \{3, 6\}$) & Frozen / Stage~III \\
  \bottomrule
  \end{NiceTabular}%
  }
  \endgroup
\end{table}

\subsection{Optimization Objectives and Hyperparameters}
\label{app:impl_optim}

\paragraph{Turn-Taking Gate Reference Self-Distillation and Tiled Full-Vocabulary Alignment.}
To ensure that jointly distilling the 16-station causal audio adapter never shifts 240\,ms end-of-turn (EOT) endpointing or speaker diarization behavior, we freeze the linear turn-taking and speaker-diarization heads atop the causal audio adapter. Because turn handoff in full-duplex interaction depends jointly on utterance completion and speaker stability, we form a combined turn-state logit $z_t^{\text{gate}} = z_t^{\text{eot}} + \eta\, z_t^{\text{spk}}$ ($\eta = 0.25$) at each speech slot $t \in \mathcal{S}_{\text{aud}}$ and regularize it against the initial pre-distillation snapshot $\bar{z}_t^{\text{gate}}$ across spoken turns:
\begin{equation}
\begin{gathered}
\mathcal{L}_{\text{gate}} = \frac{1}{|\mathcal{S}_{\text{aud}}|} \sum_{t \in \mathcal{S}_{\text{aud}}} \mathrm{KL}\Bigl( \mathrm{softmax}\bigl(\bar{z}_t^{\text{gate}}\bigr) \,\Big\|\, \mathrm{softmax}\bigl(z_t^{\text{gate}}\bigr) \Bigr).
\end{gathered}
\label{eq:supp_gate_kl}
\end{equation}
Because materializing dense teacher-student logit tensors over the $248{,}320$-token output head across packed 128K trajectories would create an activation-memory bottleneck whereas top-$K$ truncation biases tail action-token probabilities, we evaluate exact full-vocabulary forward KL in Equation~\ref{eq:self_distill} without vocabulary truncation by tiling output projection and log-softmax normalization in 256-token chunks. Under global anchor weight $\lambda_{\text{anc}} = 1.0$, pre-decision hidden-state anchors $u \in \mathcal{S}_{\text{anc}}$ assign relative boundary weight $1.2$ to immediate post-audio turn transitions and $0.80$ to pre-\texttt{<think>} boundaries prior to subsequent visual actions across multi-screenshot trajectories, focusing alignment on spoken handoffs while preventing recurrent \texttt{GDN} drift. Table~\ref{tab:supp_optim} lists all hyperparameters for Stages~I--III with AdamW~\cite{loshchilov2017decoupled}.

\begin{table}[htbp]
  \centering
  \BenchmarkTableFont
  \caption{\textbf{Optimization hyperparameters for Stage~I/II paralinguistic zero-CE self-distillation and Stage~III self-chained MTP distillation.} All foundation encoder and VLM weights remain frozen across every stage.}
  \label{tab:supp_optim}
  \begingroup
  \fontsize{8.1}{9.9}\selectfont
  \setlength{\tabcolsep}{5.0pt}
  \renewcommand{\arraystretch}{1.15}
  \begin{NiceTabular}{@{}>{\raggedright\arraybackslash}p{156pt}>{\raggedright\arraybackslash}p{278pt}@{}}
  \CodeBefore
    \rowcolor{benchmarkpurple}{5,10}
  \Body
  \toprule
  \textbf{Optimization Component} & \textbf{Configuration} \\
  \midrule
  Optimizer \& numerical precision & AdamW~\cite{loshchilov2017decoupled}, $(\beta_1, \beta_2) = (0.9, 0.95)$, \texttt{BF16}/\texttt{FP32} mixed precision \\
  Learning-rate schedule \& clipping & Linear warmup with cosine decay, global $\ell_2$ gradient norm clip $1.0$ \\
  Stage~I/II peak learning rates & $1.2 \times 10^{-4}$ (\texttt{CrossLink}), $0.35\times$ (causal audio adapter), $0.10\times$ ($e_{\text{slot}}$) \\
  Stage~I/II self-distillation weights & $\lambda_{\text{CE}} = 0.0$, forward KL $1.0$, $\lambda_{\text{hid}} = 0.5$ ($\beta = 0.15$), $\lambda_{\text{anc}} = 1.0$, $\lambda_{\text{gate}} = 0.3$ \\
  Tiled KL \& boundary formulation & Exact 256-token tiled full-vocab KL (248K vocab), gate mix $\eta = 0.25$, boundary weights $(1.2, 0.80)$ \\
  Regularization \& sequence packing & $L_2$ anchor $\lambda_{\text{reg}} = 4 \times 10^{-5}$, 16-segment activation checkpointing, 128K variable-length packing~\cite{dao2024flashattention} \\
  Distant screenshot folding policy & Retain initial screen anchor and latest high-resolution window ($K_{\max} = 5$), fold older screens~\cite{song2026rethinking} \\
  Stage~III MTP peak learning rate & $6.0 \times 10^{-5}$ (VLM, \texttt{ViT}, causal audio adapter, and \texttt{CrossLink} frozen) \\
  Stage~III self-chaining schedule & Two-step rollout $p_{\text{chain}} = 0.65$, $(\gamma_1, \gamma_2) = (1.0, 0.45)$, $\alpha = 0.50$ \\
  \bottomrule
  \end{NiceTabular}
  \endgroup
\end{table}

\subsection{Asynchronous Streaming Engine and Multi-GPU Speculative Verification}
\label{app:impl_engine}

\paragraph{Multi-Slot Zero-Copy State Arena and Concurrent Tail Overlap.}
To avoid redundant multimodal prefill during live full-duplex interaction, our serving runtime maintains pre-allocated state slots caching full-attention KV buffers and \texttt{GDN} recurrent states across all 40 hybrid layers in \texttt{Skydive-Neo-OSS} (10 FA and 30 \texttt{GDN}, $\mathrm{TP}=2, k=5, M=6$) and all 64 hybrid layers in \texttt{Skydive-Neo-Internal} (16 FA and 48 \texttt{GDN}, $\mathrm{TP} \in \{2, 8\}, k \in \{3, 6\}$): (i) \texttt{Sys} stores the invariant system prompt and tool schema prefix, (ii) \texttt{Screen} asynchronously pre-encodes incoming 720P/1080P screenshots during ongoing user speech, (iii) \texttt{Turn~0} snapshots the initial spoken instruction anchor so distant screenshot folding or mid-task overrides restore clean prefix states via pointer updates in under $0.1$\,ms, (iv) \texttt{Live} commits streaming 240\,ms speech blocks incrementally as the user speaks, and (v) \texttt{Reply} isolates side remarks before resuming suspended GUI workflows, complemented by folded-anchor cache slots in \texttt{Skydive-Neo-OSS}. At neural EOT, audio-tail speaker-prosody extraction overlaps the acoustic trunk tail pass, saving $195$\,ms of voice TTFT.

\paragraph{Graph-Captured Verification and Bounded State-Reclamation Mechanisms.}
Across both $\mathrm{TP} = 2$ ($k = 3, M = 4$) and $\mathrm{TP} = 8$ ($k = 6, M = 7$), speculative drafting and target verification execute inside a single captured execution graph with zero vocabulary pruning ($248{,}320$ tokens) and zero visual token pruning:
\begin{itemize}
    \item \textbf{Register-fused multi-step \texttt{GDN} recurrence:} Rather than round-tripping intermediate recurrent states through global memory at each draft token, all $M = k + 1$ candidate positions advance sequentially through the delta-rule state update inside on-chip registers in one fused kernel launch, rolling back rejected draft states via $\mathcal{O}(1)$ slot-pointer updates.
    \item \textbf{Shared-KV grouped-query causal attention:} Query heads within each GQA group load cached key-value slices once into shared on-chip memory across dynamic sequence partitions and all $M$ verification tokens, reducing KV memory bandwidth to one-third during parallel target verification.
    \item \textbf{Vectorized peer-to-peer (P2P) all-reduce and distributed argmax:} Direct 16-byte vectorized P2P cross-device reads are fused into residual addition and \texttt{RMSNorm} across all 64 hybrid layers ($2.15\times$ faster synchronization than ring all-reduce), followed by a P2P local-top-1 exchange for exact global argmax verification across $248{,}320$ tokens without gathering full logit tensors.
    \item \textbf{Graph-captured stochastic decoding with LRU snapshot reclamation:} Multi-image temperature sampling executes inside a static single-GPU graph paired with adaptive least-recently-used (LRU) KV-snapshot reclamation to bound device memory across long-horizon trajectories, eliminating eager-dispatch overhead and lowering 1080P median step latency $3.0\times$ from $9{,}100$\,ms to $3{,}033$\,ms.
\end{itemize}

\section{Evaluation Protocols}
\label{app:eval}

\subsection{Skydive-12 Full-Duplex Desktop Suite}
\label{app:eval_skydive12}

Existing desktop benchmarks~\cite{xie2024osworld,li2025screenspot,yuan2026osworld2} lock user input until episode termination. Following real-world disfluent voice-agent principles~\cite{lin2026full}, Skydive-12 evaluates 12 bilingual (Mandarin and English) scenarios with zero training overlap across six full-duplex interaction regimes (Table~\ref{tab:supp_skydive12}). Every scenario executes on live desktop interfaces to assess end-to-end task completion alongside mid-task voice responsiveness.

\begin{table}[htbp]
  \centering
  \BenchmarkTableFont
  \caption{\textbf{Scenario specifications of the} Skydive-12 \textbf{bilingual full-duplex desktop benchmark.} All 12 scenarios enforce zero overlap with training prompts and spoken waveforms.}
  \label{tab:supp_skydive12}
  \begingroup
  \fontsize{8}{9.6}\selectfont
  \setlength{\tabcolsep}{3.8pt}
  \renewcommand{\arraystretch}{1.13}
  \resizebox{\linewidth}{!}{%
  \begin{NiceTabular}{@{}>{\raggedright\arraybackslash}p{40pt}c>{\raggedright\arraybackslash}p{98pt}>{\raggedright\arraybackslash}p{274pt}@{}}
  \CodeBefore
    \rowcolor{benchmarkpurple}{2,4,6,8,10,12}
  \Body
  \toprule
  \textbf{ID} & \textbf{Lang.} & \textbf{Full-Duplex Regime} & \textbf{Interactive Desktop Scenario} \\
  \midrule
  \texttt{SD01} & ZH & Long-horizon pipeline & Multi-step spreadsheet filtering, revenue sorting, and CSV export \\
  \texttt{SD02} & EN & Long-horizon pipeline & Multi-tab browser privacy setup and default search update \\
  \texttt{SD03} & ZH & Multi-turn collaboration & Three-turn progressive spoken document drafting and archiving \\
  \texttt{SD04} & EN & Multi-turn collaboration & Three-turn cross-app system check and structured ticket filing \\
  \texttt{SD05} & ZH & Mid-task voice pivot & Spoken override mid-photo-edit switching to a Notes memo \\
  \texttt{SD06} & EN & Mid-task voice pivot & Mid-execution spoken query override during browser search \\
  \texttt{SD07} & ZH & Chatter resilience & Interleaved daily remarks without losing the active GUI goal \\
  \texttt{SD08} & EN & Chatter resilience & Background phone side-talk filtered during ticket completion \\
  \texttt{SD09} & ZH & Zero-click screen QA & Live visual question answering via \texttt{reply} without stray clicks \\
  \texttt{SD10} & ZH/EN & Code-switched combo & Bilingual side-chatter filtering with mid-task filename revision \\
  \texttt{SD11} & EN & Long-horizon + folding & Extended photo-studio edit and PNG export with screen folding \\
  \texttt{SD12} & EN & Dialogue-to-GUI pivot & Spoken greeting via \texttt{reply} transitioning into desktop control \\
  \bottomrule
  \end{NiceTabular}%
  }
  \endgroup
\end{table}

\subsection{Skydive-Real-20 Live-Streaming Disfluency Suite}
\label{app:eval_real20}

To stress-test full-duplex agency under realistic spoken disfluencies and streaming chunk delivery, Skydive-Real-20 comprises 20 zero-overlap bilingual scenarios (\texttt{SR01}--\texttt{SR20}, Table~\ref{tab:supp_real20}) executed through the live streaming pipeline with asynchronous 720P screen pre-encoding and a 200-token micro-reasoning budget. The suite targets ten recurring failure modes of cascaded and turn-based voice agents: phonetic entity confusions (\texttt{SR01}, \texttt{SR02}), intra-utterance lexical and numerical self-repair (\texttt{SR03}, \texttt{SR15}), mid-task visual QA with automatic task resumption (\texttt{SR04}, \texttt{SR05}), hesitant pauses requiring execution restraint (\texttt{SR12}), background media ignore (\texttt{SR10}), explicit user takeover halts (\texttt{SR11}), GUI error recovery (\texttt{SR07}, \texttt{SR08}), and multi-line code or terminal entry (\texttt{SR06}, \texttt{SR13}).

\begin{table}[htbp]
  \centering
  \BenchmarkTableFont
  \caption{\textbf{Scenario taxonomy of the} Skydive-Real-20 \textbf{live-streaming disfluency benchmark.} All 20 scenarios run through the streaming audio-chunk and screen pre-encoding pipeline.}
  \label{tab:supp_real20}
  \begingroup
  \fontsize{8}{9.6}\selectfont
  \setlength{\tabcolsep}{3.8pt}
  \renewcommand{\arraystretch}{1.14}
  \resizebox{\linewidth}{!}{%
  \begin{NiceTabular}{@{}>{\raggedright\arraybackslash}p{78pt}c>{\raggedright\arraybackslash}p{112pt}>{\raggedright\arraybackslash}p{244pt}@{}}
  \CodeBefore
    \rowcolor{benchmarkpurple}{2,4,6,8,10}
  \Body
  \toprule
  \textbf{Scenario IDs} & \textbf{Lang.} & \textbf{Disfluency / Duplex Axis} & \textbf{Interactive Challenge \& Expected Behavior} \\
  \midrule
  \texttt{SR01}, \texttt{SR02} & ZH & Phonetic entity correction & Disambiguate homophone sites and mid-flight entity edits \\
  \texttt{SR03}, \texttt{SR15} & ZH & Intra-utterance self-repair & Resolve mid-sentence target and numerical negations \\
  \texttt{SR04}, \texttt{SR05} & ZH & Mid-task QA \& resumption & Answer live screen queries via \texttt{reply} and resume tasks \\
  \texttt{SR06}, \texttt{SR13} & EN/ZH & Code \& SSH code-switching & Multi-line Python typing and bilingual SSH terminal input \\
  \texttt{SR07}, \texttt{SR08} & ZH/EN & Visual error recovery & Recover from unresponsive double-clicks and unfocused modals \\
  \texttt{SR09}, \texttt{SR20} & ZH/EN & Post-completion follow-up & Three-turn progressive form filing and post-completion QA \\
  \texttt{SR10}, \texttt{SR11} & ZH & Media ignore \& takeover & Ignore background video speech and halt on user takeover \\
  \texttt{SR12} & ZH & Hesitation pause restraint & Hold execution across mid-sentence pauses without early clicks \\
  \texttt{SR14}, \texttt{SR16} & EN & Scroll \& hotkey recovery & Scroll to off-screen controls and trigger tab-restore hotkeys \\
  \texttt{SR17}, \texttt{SR18}, \texttt{SR19} & ZH/EN & Parameter \& spatial refine & Greeting-to-GUI toggle, resolution edits, and grid grounding \\
  \bottomrule
  \end{NiceTabular}%
  }
  \endgroup
\end{table}

\subsection{Self-Converted Voice OSWorld-Verified and Acoustic Disfluency Audit}
\label{app:eval_osworld}

\paragraph{Pure-GUI Protocol and Diagnostic Scope of Spoken OSWorld-Verified.}
Because OSWorld-Verified~\cite{xie2024osworld} has no official spoken track, we convert its written prompts into 16\,kHz speech via TTS while stripping all prompt text at the model input ($100\%$ zero text leakage verified across $15{,}095$--$16{,}464$ calls per 361-task voice run and $1{,}826$--$2{,}386$ calls per 64-task run). All main-table runs in Table~\ref{tab:exp_osworld_voice} use the pure-GUI action space (\mbox{\texttt{computer\_use}} mouse and keyboard actions on screenshots without external Bash tools, 100-step cap, temperature $0.7$, four-image active window with distant screenshot folding, and equal-weight raw task rewards averaged over all 361 tasks with runtime errors retained as zero). Full 361-task pure-GUI evaluations cover \texttt{Qwen4-35B-A3B (Text)}, \texttt{Agent-Venus-35B (Text)}~\cite{venus2026agentvenus}, \texttt{Skydive-Neo-OSS}, \texttt{Skydive-Neo-Venus-ZS}, and \texttt{Skydive-Neo-Venus}, while \texttt{Skydive-Neo-Internal} is evaluated on the stratified 64-task, 10-domain subset (\texttt{All-64}, plus the 40-task distortion-free \texttt{Clean-40} subset after excluding 24 waveforms with TTS word drops). Because 64-task and 361-task denominators differ in domain weights and thinking budgets, \texttt{Internal} and \texttt{OSS} are compared directly only on matched 64-task runs (Appendix~\ref{app:res_osworld}). Unspelled written literals (emails, URLs, paths, flags, and formulas) impose an inherent vocalization penalty on all voice agents, and closed-source OpenAI Skydive ($\approx 51.76\%$ on \texttt{Clean-40}) is cited only in prose due to proprietary product-wrapper differences.

\paragraph{Natural Spoken GUI Grounding and Multi-Condition Acoustic Audit.}
To evaluate natural spoken GUI precision free of written-literal synthesis bias, we pair 24 multi-step spoken GUI actions across eight desktop trajectories (measuring step accuracy, action-type parity, pixel coordinate drift, and encoder feature cosine similarity) with five adversarial spoken commands (\texttt{H01}--\texttt{H05}) tested across four paired acoustic conditions: human microphone speech ($-24.9$\,dBFS mean level), neural TTS ($-18.4$\,dBFS), attenuated quiet speech ($-36.5$\,dBFS), and adaptive gain ($-27.6$\,dBFS), alongside bilingual code-switching against streaming ASR cascades.

\section{Additional Results}
\label{app:results}

\subsection{Matched 64-Task Progression, Duplex Endpointing, and Audio Understanding}
\label{app:res_osworld}

Table~\ref{tab:supp_val_osworld}a tracks held-out validation forward KL and teacher agreement on \texttt{Skydive-Neo-Internal} across pre-distillation initialization (Step~0), \texttt{CrossLink}-only zero-CE distillation, and full joint zero-CE distillation, which cuts aggregate cross-modal KL by $58.3\%$ ($0.1423 \to 0.0594$, $95.67\%$ agreement), desktop GUI KL by $67.1\%$ ($0.1121 \to 0.0369$), and 6--18 step multi-image KL by $55.7\%$ ($0.4479 \to 0.1986$) at $\mathrm{KL} = 0.0026$ on the EOT gate. Table~\ref{tab:supp_val_osworld}b compares \texttt{Skydive-Neo-Internal} and \texttt{Skydive-Neo-OSS} on the exact same 64 stratified OSWorld-Verified task IDs: under matched 100-step evaluation, \texttt{Skydive-Neo-OSS} improves over \texttt{Skydive-Neo-Internal} by $+4.09$ percentage points ($43.15\%$ vs.\ $39.06\%$, $64/64$ normal completion, reaching $100.0\%$ on \texttt{VLC} and $42.86\%$ vs.\ $14.29\%$ on \texttt{Chrome}), scores $44.16\%$ in an independent 50-step run, and reaches $54.00\%$ on those 64 IDs under the full 361-task deliberation budget ($63.55\%$ for \texttt{Qwen4-35B-A3B} text and $59.79\%$ / $73.44\%$ for \texttt{Skydive-Neo-Venus} voice / text).

Beyond GUI task execution, standalone duplex turn-taking and audio understanding audits confirm the reliability of the \texttt{Skydive-Neo-OSS} hearing-brain gate across 200 EOT turns, 199 mid-sentence pauses, and $5{,}438$ non-speech background chunks: fused endpointing reaches $95.50\%$ EOT recall ($89.00\%$ acoustic-only), $98.49\%$ pause hold, $99.17\%$ non-speech music rejection, $90.15\%$ vocal discrimination, and $0/200$ caption leaks, while scoring $65.0\%$ / $67.0\%$ / $73.0\%$ general accuracy across \texttt{off} / \texttt{low} / \texttt{high} thinking modes on a 100-item random subset of MMAU \texttt{test-mini}~\cite{sakshi2024mmau} ($72.0\%$ / $66.0\%$ / $69.0\%$ on \texttt{Skydive-Neo-Venus}).

\begin{table}[htbp]
  \centering
  \BenchmarkTableFont
  \caption{\textbf{Cross-slice latent alignment progression and matched 64-task OSWorld-Verified~\cite{xie2024osworld} comparison.} Panel~(a) reports held-out forward KL ($\downarrow$) and teacher agreement ($\uparrow$) on \texttt{Skydive-Neo-Internal}, and Panel~(b) compares matched 64-task IDs across \texttt{Internal} and \texttt{OSS} runs ($100\%$ zero text leakage on all voice runs).}
  \label{tab:supp_val_osworld}
  \begingroup
  \fontsize{8}{9.6}\selectfont
  \setlength{\tabcolsep}{3.6pt}
  \renewcommand{\arraystretch}{1.14}
  \resizebox{\linewidth}{!}{%
  \begin{NiceTabular}{@{}>{\raggedright\arraybackslash}p{172pt}ccccc@{}}
  \CodeBefore
    \rowcolor{benchmarktype}{9}
    \rowcolor{benchmarkpurple}{4,7,8}
  \Body
  \toprule
  \textbf{(a) Held-Out Validation Alignment Slice (27B)} & \BenchHead{All-Slice\\KL $\downarrow$} & \BenchHead{All-Slice\\Agree $\uparrow$} & \BenchHead{Desktop GUI\\KL / Agree} & \BenchHead{6--18 Img\\KL / Agree} & \BenchHead{EOT Gate\\KL $\downarrow$} \\
  \midrule
  Pre-Distill Init (Step 0) & 0.1423 & 92.56\% & 0.1121 / 92.69\% & 0.4479 / 89.46\% & 0.0000 \\
  Zero-CE (\texttt{CrossLink}-Only Distill.) & 0.0890 & 94.61\% & 0.0537 / 95.53\% & -- & -- \\
  \textbf{Skydive-Neo-Internal (Joint Zero-CE)} & \textbf{0.0594} & \textbf{95.67\%} & \textbf{0.0369 / 95.82\%} & \textbf{0.1986 / 92.54\%} & \textbf{0.0026} \\
  \midrule
  \textbf{(b) Matched 64-Task Subset Comparison} & \BenchHead{\texttt{All-64}\\Score $\uparrow$} & \BenchHead{\texttt{OS} / \texttt{Chrome}\\(6) / (7) $\uparrow$} & \BenchHead{\texttt{Writer} / \texttt{VLC}\\(6) / (6) $\uparrow$} & \BenchHead{\texttt{Calc} / \texttt{TBird}\\(7) / (6) $\uparrow$} & \BenchHead{Normal /\\Errors} \\
  \midrule
  Skydive-Neo-Internal (Voice, 100-Step) & 39.06\% & 33.33 / 14.29\% & \textbf{83.33} / 66.67\% & 0.00 / 50.00\% & 63 / 1 \\
  \textbf{Skydive-Neo-OSS (Voice, Matched 100-Step)} & \textbf{43.15\%} & \textbf{50.00 / 42.86\%} & 66.67 / \textbf{100.00\%} & \textbf{28.57 / 50.00\%} & \textbf{64 / 0} \\
  \textbf{Skydive-Neo-OSS (Voice, Full-Run Budget)} & \textbf{54.00\%} & \textbf{83.33 / 57.14\%} & 66.67 / \textbf{100.00\%} & 14.29 / \textbf{66.67\%} & \textbf{64 / 0} \\
  Qwen4-35B-A3B (Text Ref., Same 64 IDs) & 63.55\% & 100.00 / 42.86\% & 99.49 / 50.00\% & 28.57 / 83.33\% & 64 / 0 \\
  \bottomrule
  \end{NiceTabular}%
  }
  \endgroup
\end{table}

\subsection{Speculative Draft Depth, Multi-GPU Ablations, and Reasoning Budgets}
\label{app:res_speed}

Table~\ref{tab:supp_tp8_ablation}a,b breaks down cumulative throughput and latency gains on Skydive-Real-20 (200-token \texttt{medium} \texttt{<think>} budget, $0\%$ visual or vocabulary pruning) across progressive multi-GPU verification optimizations, draft depths $k \in \{5, 6, 7\}$, and joint paralinguistic latent alignment. Scaling from $\mathrm{TP} = 2$ ($k = 3$, $227.0$\,TPS, $511.2$\,ms voice TTFT) to $\mathrm{TP} = 8$ with fused P2P all-reduce lifts decode throughput to $556.3$\,TPS, while adding shared-KV GQA, single-graph MTP drafting, and concurrent prosody-acoustic tail overlap lowers voice TTFT by $195.3$\,ms to $315.9$\,ms at $649.9$\,TPS ($k = 6$ outperforms both $k = 5$ at $597.9$\,TPS and $k = 7$ at $633.8$\,TPS). Swapping in our jointly distilled audio bridge boosts 6-draft lossless MTP acceptance by $+7.55$ percentage points ($61.98\% \to 69.53\%$, $5.13$ tokens/verification) without altering runtime operators, reaching $662.6$\,TPS ($829$\,TPS peak), $312.6$\,ms voice TTFT, $255.2$\,ms ReAct step latency, and $500.3$\,ms deliberative EOT latency. Across controllable \texttt{<think>} budgets (\texttt{non-thinking} at $471.4$\,ms, \texttt{medium} at $656.1$\,ms, \texttt{low} at $782.0$\,ms, and \texttt{xhigh} at $1{,}090.9$\,ms), users can smoothly trade sub-500\,ms reflex speed against deeper self-correction~\cite{yu2026groundanything}.

\begin{table}[htbp]
  \centering
  \BenchmarkTableFont
  \caption{\textbf{Progressive multi-GPU speculative verification ablation and draft-depth sweep on} Skydive-Real-20. All rows run with 200-token \texttt{medium} micro-reasoning, full 720P vision, and $0\%$ token or vocabulary pruning.}
  \label{tab:supp_tp8_ablation}
  \begingroup
  \fontsize{8}{9.6}\selectfont
  \setlength{\tabcolsep}{3.5pt}
  \renewcommand{\arraystretch}{1.14}
  \resizebox{\linewidth}{!}{%
  \begin{NiceTabular}{@{}>{\raggedright\arraybackslash}p{184pt}cccccc@{}}
  \CodeBefore
    \rowcolor{benchmarktype}{2,6}
    \rowcolor{benchmarkpurple}{10}
  \Body
  \toprule
  \textbf{System \& Alignment Configuration} & \BenchHead{Draft\\$k$} & \BenchHead{Decode\\TPS $\uparrow$} & \BenchHead{Accept /\\Tok/Ver $\uparrow$} & \BenchHead{Voice\\TTFT $\downarrow$} & \BenchHead{EOT to\\Tool $\downarrow$} & \BenchHead{ReAct Step /\\Pass Rate} \\
  \midrule
  \multicolumn{7}{@{}l}{\hspace{0.4em}\strut\textbf{(a) Draft-Depth Sweep on \texttt{CrossLink}-Only Distilled Model ($\mathrm{TP}=8$ Optimized Engine)}} \\
  $\mathrm{TP}=8$ + P2P + Shared-KV + Tail Overlap & $k = 5$ & 597.9 & \textbf{71.13\%} / 4.53 & 316.4\,ms & 510.8\,ms & 299.6\,ms / 65.0\% \\
  $\mathrm{TP}=8$ + P2P + Shared-KV + Tail Overlap & $k = 6$ & \textbf{649.9} & 68.08\% / 5.04 & 315.9\,ms & 508.5\,ms & \textbf{255.2\,ms} / \textbf{70.0\%} \\
  $\mathrm{TP}=8$ + P2P + Shared-KV + Tail Overlap & $k = 7$ & 633.8 & 60.13\% / \textbf{5.17} & \textbf{313.6\,ms} & \textbf{506.8\,ms} & 289.1\,ms / 65.0\% \\
  \addlinespace[2pt]
  \multicolumn{7}{@{}l}{\hspace{0.4em}\strut\textbf{(b) Cumulative System Optimization and Latent-Speculative Synergy Ladder}} \\
  $\mathrm{TP}=2$ Collective All-Reduce Baseline & $k = 3$ & 227.0 & 82.93\% / 3.47 & 511.2\,ms & 1{,}028.0\,ms & 611.0\,ms / 65.0\% \\
  + $\mathrm{TP}=8$ Partition \& Fused P2P All-Reduce & $k = 7$ & 556.3 & -- & 450.4\,ms & 680.8\,ms & -- / 65.0\% \\
  + Shared-KV GQA + Fused MTP + Tail Overlap & $k = 6$ & 649.9 & 61.98\% / 4.68 & 315.9\,ms & 508.5\,ms & \textbf{255.2\,ms} / 65.0\% \\
  \textbf{+ Joint Paralinguistic Alignment (Skydive-Neo)} & $k = 6$ & \textbf{662.6} & \textbf{69.53\% / 5.13} & \textbf{312.6\,ms} & \textbf{500.3\,ms} & \textbf{255.2\,ms} / \textbf{65.0\%} \\
  \bottomrule
  \end{NiceTabular}%
  }
  \endgroup
\end{table}

\subsection{Qualitative Failure Modes of Streaming ASR vs.\ Paralinguistic Bridging}
\label{app:res_qual}

Table~\ref{tab:supp_asr_qual} contrasts standalone streaming ASR transcripts against \textbf{Skydive-Neo} on representative adversarial spoken commands. Streaming ASR exhibits three systematic failure modes that corrupt downstream VLM execution: (i) stripping pause boundaries and dropping negation morphemes (\texttt{H03}, turning \emph{``do not execute deployment''} into \emph{``execute deployment''}), (ii) corrupting technical domain parameters into homophones without clause boundaries (\texttt{H04}, garbling \emph{``tail padding''} and \emph{``batch size''}), and (iii) collapsing cross-lingual code-switches into unrelated English words (\emph{``Open bilibili in Chrome''} $\to$ \emph{``Open BELIEVE in Q Browser''}). Routing continuous acoustic-prosodic hidden states through \texttt{CrossLink} resolves all four cases across human mic, TTS, $-36.5$\,dBFS quiet speech, and adaptive gain without hallucinations~\cite{yu2026groundingpi}.

\begin{table}[htbp]
  \centering
  \BenchmarkTableFont
  \caption{\textbf{Qualitative audit of streaming ASR versus Skydive-Neo on adversarial speech.} Continuous \texttt{CrossLink} states retain pause cues, negations, technical parameters, and bilingual entities lost by ASR.}
  \label{tab:supp_asr_qual}
  \begingroup
  \fontsize{8}{9.6}\selectfont
  \setlength{\tabcolsep}{3.6pt}
  \renewcommand{\arraystretch}{1.15}
  \resizebox{\linewidth}{!}{%
  \begin{NiceTabular}{@{}>{\raggedright\arraybackslash}p{58pt}>{\raggedright\arraybackslash}p{124pt}>{\raggedright\arraybackslash}p{120pt}>{\raggedright\arraybackslash}p{134pt}@{}}
  \CodeBefore
    \rowcolor{benchmarkpurple}{2,3,4,5}
  \Body
  \toprule
  \textbf{Trial ID} & \textbf{Spoken User Command} & \textbf{Streaming ASR Transcript} & \textbf{Skydive-Neo Grounded GUI Action} \\
  \midrule
  \texttt{H01} (Repair) & \emph{``Set wait time to 500\,ms\dots\ No, 800\,ms, keep others.''} & Unpunctuated run-on numeral string without pause boundary & Focuses \texttt{Wait Time (ms)} and types \texttt{800} in $680.2$\,ms \\
  \texttt{H03} (Negation) & \emph{``Compare latency and drops first, do NOT deploy or delete config.''} & Drops negation morpheme (\emph{``\dots\ SIL execute deployment''}) & Clicks \texttt{Compare Latency \& Drop} safely with zero deploy clicks \\
  \texttt{H04} (Params) & \emph{``Set sample rate to 16\,kHz, tail padding 320\,ms, batch size 24.''} & Corrupts \emph{``tail padding''} and \emph{``batch size''} into homophones & Focuses \texttt{Sample Rate (Hz)} across all four acoustic levels \\
  Code-Switch & \emph{``Open bilibili in Chrome browser.''} (ZH--EN mix) & Misrecognizes target as \emph{``Open BELIEVE in Q Browser''} & Clicks Chrome address bar $(461, 120)$ to open Bilibili in $945.0$\,ms \\
  \bottomrule
  \end{NiceTabular}%
  }
  \endgroup
\end{table}

\FloatBarrier
\section{Visual Coordinate Geometry for Native-Resolution GUI Grounding}
\label{app:coords}

Because a native voice CUA executes mouse actions through the coordinate convention of its frozen VLM backbone, building \texttt{Skydive-Neo-OSS} on Qwen4-35B-A3B (which inherits $[0, 1000]$ normalized coordinates~\cite{bai2025qwen3}) raises a practical architectural question: why do general-purpose open VLMs favor $[0, 1000]$ normalization, whereas frontier computer-use systems including OpenAI's Skydive, Anthropic's Claude, and Kimi K3.2 Flash predict raw screenshot pixel coordinates? To examine how coordinate parameterization interacts with native-resolution \texttt{ViT} geometry, Table~\ref{tab:supp_coord_geometry} evaluates three models across 55 paired desktop targets spanning $1280$--$2560$\,px horizontal resolutions and $16{:}9$ versus native $21{:}9$ ultrawide displays under each model's native coordinate prompt: Kimi K3.2 Flash (raw pixels, spatial stride $S = 28$\,px per merged visual token via \texttt{MoonViT-V2}~\cite{kimiteam2026kimik3}), Qwen4-35B-A3B ($[0, 1000]$ normalized, $S = 32$\,px), and DeepSeek-V4.1-Flash (evaluated under both raw pixels and $[0, 1000]$, $S = 42$\,px).

\begin{table}[htbp]
  \centering
  \BenchmarkTableFont
  \caption{\textbf{Paired desktop GUI coordinate grounding across resolution tiers and display aspect ratios ($N = 55$).} We report strict hit rate ($\uparrow$) and median normalized $L_2$ distance ($\downarrow$) under each model's native coordinate convention alongside its merged \texttt{ViT} token stride $S$.}
  \label{tab:supp_coord_geometry}
  \begingroup
  \fontsize{7.9}{9.6}\selectfont
  \setlength{\tabcolsep}{4.2pt}
  \renewcommand{\arraystretch}{1.14}
  \resizebox{\linewidth}{!}{%
  \begin{NiceTabular}{@{}>{\raggedright\arraybackslash}p{168pt}cccc@{}}
  \CodeBefore
    \rowcolor{benchmarktype}{2}
    \rowcolor{benchmarkpurple}{6}
  \Body
  \toprule
  \textbf{Evaluation Slice ($N$ Paired Targets)} & \BenchHead{Sample\\Count} & \BenchHead{\textbf{Kimi K3.2 Flash}\\Raw Pixels ($S = 28$\,px)} & \BenchHead{\textbf{Qwen4-35B-A3B}\\$[0, 1000]$ ($S = 32$\,px)} & \BenchHead{\textbf{DeepSeek-V4.1-Flash}\\Pixels / $[0, 1000]$ ($S = 42$\,px)} \\
  \midrule
  All Paired Desktop Targets & $N = 55$ & \textbf{78.2\%} ($L_2$\,5.2\%) & 54.5\% ($L_2$\,21.8\%) & 25.5\% / 18.2\% \\
  \addlinespace[2pt]
  Resolution Tier: $1280$\,px Width & $N = 19$ & \textbf{68.4\%} ($L_2$\,11.8\%) & 47.4\% ($L_2$\,29.8\%) & 26.3\% / 15.8\% \\
  Resolution Tier: $1920$\,px Width & $N = 18$ & \textbf{83.3\%} ($L_2$\,3.3\%) & 61.1\% ($L_2$\,14.1\%) & 38.9\% / 22.2\% \\
  Resolution Tier: $2560$\,px (2K) Width & $N = 18$ & \textbf{83.3\%} ($L_2$\,\textbf{2.2\%}) & 55.6\% ($L_2$\,23.6\%) & 11.1\% / 16.7\% \\
  \addlinespace[2pt]
  Native $21{:}9$ Ultrawide macOS Desktops & $N = 30$ & \textbf{86.7\%} ($L_2$\,5.2\%) & 46.7\% ($L_2$\,24.3\%) & 20.0\% / 10.0\% \\
  Cross-OS $16{:}9$ Standard Desktops & $N = 25$ & \textbf{68.0\%} ($L_2$\,5.5\%) & 64.0\% ($L_2$\,21.3\%) & 32.0\% / 28.0\% \\
  Forced Aspect Distortion ($21{:}9 \leftrightarrow 16{:}9$) & $N = 25$ & \textbf{68.0\%} ($L_2$\,5.9\%) & 52.0\% ($L_2$\,26.7\%) & 28.0\% / 24.0\% \\
  \bottomrule
  \end{NiceTabular}%
  }
  \endgroup
\end{table}

\paragraph{Fixed-Slope Linear Patch Counting vs.\ Variable-Denominator Division.}
The sharpest divergence in Table~\ref{tab:supp_coord_geometry} appears across aspect ratios and 2K displays: Qwen4-35B-A3B matches $64.0\%$ on standard $16{:}9$ screens but drops by $17.3$ percentage points to $46.7\%$ on native $21{:}9$ ultrawide macOS screens, and its accuracy recedes from $61.1\%$ ($L_2 = 14.1\%$) at $1920$\,px to $55.6\%$ ($L_2 = 23.6\%$) at $2560$\,px. In contrast, Kimi K3.2 Flash reaches $86.7\%$ on $21{:}9$ ultrawide screens and tightens its median $L_2$ error monotonically from $11.8\%$ ($1280$\,px) to $3.3\%$ ($1920$\,px) and $2.2\%$ ($2560$\,px). While backbone active capacity and GUI post-training also affect total scores, the aspect-ratio and resolution trends follow directly from token-to-coordinate geometry. In a native-resolution \texttt{ViT}, each merged visual token covers a fixed physical stride of $S \times S$ pixels and enters the language model with integer 2D grid indices $(i, j) \in \{0, \dots, N_w - 1\} \times \{0, \dots, N_h - 1\}$ under 2D rotary positional encoding. Predicting raw pixels versus $[0, 1000]$ coordinates requires the transformer to compute two distinct mappings in one forward pass without a scratchpad~\cite{wang2025ruler}:
\begin{equation}
\begin{gathered}
x_{\text{px}}(i) = i \cdot S + \delta_x, \qquad \frac{\partial x_{\text{px}}}{\partial i} = S = \text{const}, \\
x_{\text{norm}}(i, N_w) = \mathrm{round}\!\left(\frac{i + \delta_x / S}{N_w} \times 1000\right), \qquad \frac{\partial x_{\text{norm}}}{\partial i} \approx \frac{1000}{N_w},
\end{gathered}
\label{eq:coord_geometry}
\end{equation}
where $(\delta_x, \delta_y) \in [0, S)^2$ denotes the sub-patch offset. Under raw pixel parameterization, coordinate readout is a constant-slope affine counting rule: the tenth horizontal patch always maps near $10 S$ pixels regardless of total width $W = N_w S$ or aspect ratio. Under $[0, 1000]$ normalization, the coordinate span per visual token shifts with every resolution and aspect ratio (on Qwen4-35B-A3B with $S = 32$\,px, one horizontal token spans $25.0$ units at $1280 \times 704$ in $16{:}9$ but $12.5$ units at $2560 \times 1088$ in $21{:}9$), forcing attention heads to pool global width $N_w$ for variable-denominator division while incurring $2.56$--$3.84$\,px quantization steps on 2K--4K displays.

\paragraph{Stretch-to-Grid vs.\ Top-Left Pad-to-Grid and High-Resolution Coverage.}
Input preprocessing and coordinate parameterization form a tightly coupled pair. Open general-purpose VLMs shifted from raw pixels in Qwen2.5-VL~\cite{bai2025qwen2} back to $[0, 1000]$ normalization in Qwen3-VL~\cite{bai2025qwen3} and Qwen4-35B-A3B alongside stretch-to-grid resizing (\texttt{smart\_resize}), which anisotropically rescales non-multiple screenshots (such as $1920 \times 1080$ on a $32$\,px grid) to eliminate padding tokens and tolerate silent server-side scaling. Stretching warps horizontal and vertical pixel strides unevenly (echoed by the drop under forced $21{:}9 \leftrightarrow 16{:}9$ distortion in Table~\ref{tab:supp_coord_geometry}), while inference-time prompts cannot switch a $[0, 1000]$-trained model back to pixels ($0.0\%$ pixel-space hits on Qwen4-35B-A3B). By contrast, native-pixel designs preserve $1{:}1$ input geometry at the protocol and processor boundary: Anthropic's Claude rejects oversized screenshots rather than silently downsampling them, OpenAI's Skydive indexes streaming and high-resolution \texttt{inspect} frames directly in picture pixels, and $1{:}1$ pad-to-grid processors such as Inkling~2 anchor screenshots at top-left $(0, 0)$ while padding only the right and bottom remainder with an out-of-range sub-black sentinel ($-1/255$). Whereas right or bottom padding shifts the global denominator of $[0, 1000]$ coordinates, top-left $(0, 0)$ padding leaves every valid pixel's affine offset $(i \cdot S + \delta_x, j \cdot S + \delta_y)$ completely invariant and aligned with OS accessibility and DOM boxes~\cite{yu2026groundingpi,wei2026zoomlynx}, enabling precise DOM localization even at a token-efficient $40$\,px stride. Meanwhile, DeepSeek-V4.1-Flash ($S = 42$\,px) confirms that raw pixels outperform $[0, 1000]$ within its native $1280$--$1920$\,px regime ($26.3\%$--$38.9\%$ vs.\ $15.8\%$--$22.2\%$) but still require high-resolution positional coverage to avoid degrading at $2560$\,px ($11.1\%$). Because \texttt{Skydive-Neo} decouples its \texttt{CrossLink} voice organ from the frozen VLM spine, pairing a $(0, 0)$-anchored $1{:}1$ pad-to-grid visual processor with a native-pixel backbone~\cite{kimiteam2026kimik3} offers a clean upgrade path for ultrawide and 2K GUI control.

\end{document}